\documentclass[aps,prd,two column,
reprint,
superscriptaddress,
longbibliography]{revtex4-2}

\usepackage[T1]{fontenc}
\usepackage[utf8]{inputenc}
\usepackage{amsmath,amssymb,amsthm,bm}
\usepackage{graphicx}
\usepackage{dcolumn}
\usepackage{hyperref}
\usepackage{xcolor}
\usepackage{physics}
\usepackage{mathtools}
\usepackage{float}
\usepackage{refstyle}

\begin{document}
	
	\title{
    Thermal NRQCD Corrections to the Heavy-Quark Potential and Their Implications for Quarkonium in Quark-gluon-plasma}
	
	%------------------------------------------------
	% Authors and affiliations
	%------------------------------------------------
	\author{Sandeepan Sahoo}
	\email{sandeepan@iitgn.ac.in}
    \author{Diwakar Gaur}
    \email{diwakar.gaur@iitgn.ac.in}
	\affiliation{Department of Physics, Indian Institute of Technology Gandhinagar, Gandhinagar, India}

	\author{Vinod Chandra}
	\email{vchandra@iitgn.ac.in}
	\affiliation{Department of Physics, Indian Institute of Technology Gandhinagar, Gandhinagar, India}

	%------------------------------------------------
	% Date
	%------------------------------------------------
	
	\date{\today}
	
	%------------------------------------------------
	% Abstract
	%------------------------------------------------
	
	\begin{abstract}

 To account for finite heavy-quark mass effects in a thermal medium, we derive and incorporate nonrelativistic QCD (NRQCD) corrections up to $\mathcal{O}(1/m_Q^2)$ in both the real and imaginary parts of the interquark potential. To investigate the effects of these corrections on the in-medium properties of quarkonia, we numerically solve the radial Schr\"odinger equation for the Karsch-Mehr-Satz (KMS) potential to obtain wave functions, binding energies, thermal widths, and dissociation temperatures for both charmonium and bottomonium states, treating the NRQCD corrections perturbatively. We further employ a cylindrically expanding Bjorken fireball model to calculate the survival probabilities and $R_{AA}$ for these states and investigate the dependence of these observables on the QGP evolution and collision centrality, as well as the changes induced by the NRQCD corrections. We find that the corrections increase the suppression $1-R_{AA}$ of $\Upsilon(1S)$ by 5--13\% relative to the uncorrected results, with the largest effect in peripheral collisions, whereas for $J/\psi$, the increase is appreciable only in peripheral collisions (up to 8\%). With the NRQCD corrections, the $\Upsilon(1S)$ $R_{AA}$ agrees with CMS data at $\sqrt{s_{NN}}=5.02$~TeV for $N_{\rm part}\gtrsim 130$, within our treatment of the width below the dissociation temperature. In contrast, the $J/\psi$ $R_{AA}$ falls below ALICE data at 2.76~TeV beyond the most peripheral collisions, as expected in the absence of regeneration. Thus, NRQCD corrections could play a crucial role in understanding quarkonium spectroscopy in a thermal medium.

	\end{abstract}
	
	%------------------------------------------------
	% Keywords/PACS (optional)
	%------------------------------------------------
	%\keywords{keyword1, keyword2}
	%\pacs{12.38.Mh, 25.75.Nq}
	
	\maketitle
	
	%================================================
	%================================================

\section{Introduction}
\label{intro}

Quantum Chromodynamics (QCD) predicts that strongly interacting matter
undergoes a transition from a confined hadronic phase to a deconfined
quark--gluon plasma (QGP) at sufficiently high temperature and energy
densities. Such conditions are created in relativistic heavy-ion collisions
at RHIC and the LHC. Heavy quarkonia are particularly valuable probes of
this medium because the large heavy-quark mass provides a separation of
scales that permits their dynamics to be studied using nonrelativistic
effective theories \cite{Brambilla2005,Bodwin1995}. Their bound-state
structure is also directly sensitive to modifications of the heavy
quark--antiquark interaction in the thermal medium.

The original picture of quarkonium suppression in a QGP was formulated by
Matsui and Satz, who proposed that color screening weakens the attractive
interaction between a heavy quark and antiquark and can prevent the formation
or survival of quarkonium states \cite{Matsui1986}. This screening picture
has subsequently been developed into quantitative descriptions based on
lattice QCD \cite{Ali2023Quarkonium}, effective field theories, and potential models. Lattice QCD
provides nonperturbative information on the temperature dependence of
quarkonium correlation functions and spectral functions, while
potential-NRQCD provides a systematic framework for relating the relevant
thermal scales to heavy-quark bound-state dynamics
\cite{Brambilla2005,Brambilla2008}. In particular, lattice studies
based on reconstructed spectral functions have provided evidence for the
sequential modification of quarkonium states with increasing temperature,
with weakly bound excited states being affected before the more tightly
bound ground states \cite{Satz2006,Mocsy2013}.

An important development in this direction has been the extraction of the
real-time heavy-quark potential from lattice QCD. Rothkopf and collaborators
showed that the potential obtained from the spectral structure of the
thermal Wilson loop is, in general, complex: its real part describes the
temperature-dependent modification of the binding interaction, while its
imaginary part generates a thermal width associated with interactions with
the medium \cite{Rothkopf2012}. Subsequent lattice-QCD-based potential
calculations have used this complex potential to determine the in-medium
spectra of charmonium and bottomonium and to study their sequential melting
\cite{Burnier2015,Rothkopf2016}. These studies demonstrate that quarkonium
dissociation is not determined by color screening alone, but also involves
thermal scattering and the resulting broadening of the bound states. The
same picture is supported by lattice NRQCD studies of in-medium
quarkonium spectral functions, which find systematic modifications of both
$S$- and $P$-wave states with increasing temperature
\cite{Kim2015,Kim2018}.

A useful characterization of this in-medium modification is the
dissociation temperature, $T_D$, at which a given quarkonium state ceases to
be a well-defined bound state according to a specified criterion. Potential
models determine $T_D$ from the temperature dependence of the binding
energy, while lattice spectral-function calculations identify it through
the disappearance or strong broadening of the corresponding spectral
structure. The precise value of $T_D$ depends on the definition employed,
and for excited and especially $P$-wave states the transition from a bound
state to the continuum can occur gradually rather than abruptly
\cite{Burnier2015,Burnier2016}. Nevertheless, the hierarchy of dissociation
temperatures provides a useful measure of the sequential modification of
quarkonium in the QGP. In particular, the tightly bound $J/\psi$ is expected
to survive to higher temperatures than the more weakly bound excited
charmonium states.

For an evolving QGP, however, a dissociation temperature alone does not
fully characterize the fate of a quarkonium state. A state produced in the
initial hard collision can spend a finite time propagating through a medium
whose temperature changes continuously. Its survival is therefore governed
by the accumulated thermal width along its trajectory. Such a treatment
connects the static information contained in the in-medium potential and
dissociation temperature to the real-time evolution of quarkonium in the
medium. The evolution of such states for bottomonium has been studied using hydrodynamic evolution frameworks \cite{Islam2020, Islam2021}. More complete approaches formulate this evolution in the language
of open quantum systems, where screening, thermal scattering, decoherence,
and regeneration (also referred to as recombination) can be treated within a common framework
\cite{Rothkopf2020}.

The experimentally relevant observable is the nuclear modification factor,
$R_{AA}$, which measures the modification of the quarkonium yield in
nucleus--nucleus collisions relative to the corresponding proton--proton
production after scaling by the nuclear overlap. In a suppression-dominated
picture, the survival probability of initially produced quarkonia provides
the microscopic input to $R_{AA}$. A realistic calculation must additionally
average the survival probability over the production geometry and the
space-time evolution of the QGP, and for charmonium may also require
feed-down and regeneration contributions, either continuously in the QGP \cite{Rapp2010} or at the phase boundary \cite{BraunMunzinger2000,Andronic2007PLB}.

 The incorporation of finite-heavy-quark-mass effects provides a crucial step towards extending the potential-based description of quarkonium in a thermal medium. Within NRQCD and pNRQCD, the leading relativistic corrections generate the Darwin, spin-spin, spin-orbit, and tensor interactions, which govern the fine and hyperfine structure of quarkonium~\cite{EichtenFeinberg1981,Brambilla2005}. These interactions can undergo nontrivial thermal modifications, as demonstrated in finite-temperature pNRQCD studies~\cite{Brambilla:2011zk}. Moreover, the complex nature of the in-medium heavy-quark potential, arising from thermal scattering and Landau damping, introduces additional modifications to the quarkonium binding energies and decay widths~\cite{Rothkopf2012,Laine2007,Brambilla2011}. It is therefore important to investigate the combined effects of finite-temperature relativistic corrections in both the real and imaginary parts of the interaction, particularly when the confining contribution is retained in view of the hadronic medium-to-QGP crossover. This sets the broader motivation of our work. In this work,  we incorporate the leading $\mathcal{O}(1/m_Q^2)$ NRQCD corrections into the KMS potential and investigate their implications for the binding energies, thermal widths, dissociation temperatures, and suppression of charmonium and bottomonium states.

While lattice-QCD-based potentials and finite-temperature effective
theories have substantially improved the description of quarkonium in the
QGP, most potential-model calculations focus primarily on the modification
of the Coulomb interaction. Since it has an exact solution for the Schr\"{o}dinger equation, the hydrogen-like analytical wavefunctions are commonly used for quarkonium states while the string part is completely ignored. Furthermore, in a thermal setting, the potential becomes Debye-screened. However, since there is no closed-form solution to even a screened Yukawa-like term, much less a fully Debye-screened potential including the string part, the use of such hydrogen-like wavefunctions is common. \\

We seek to incorporate the effects of the string term as well as the NRQCD terms by starting out with the Karsch-Mehr-Satz (KMS) potential for the heavy quark-antiquark potential and derive screening corrections to these terms using the Debye mass obtained from the longitudinal part of the gluon polarization tensor $\Pi_{00}$, since all of these terms are themselves dependent on the heavy quark-antiquark potential. 
While there are works that obtain imaginary potentials for the NRQCD terms from the lattice \cite{Bala2026},  we derive the imaginary parts of the NRQCD terms
using the imaginary part of the Coulomb and string parts obtained due to Landau damping. \\

We solve the Schr\"{o}dinger equation for the KMS potential to obtain wavefunctions and binding energies and incorporate the previously derived terms as perturbative corrections. Using the numerically obtained wavefunctions, we calculated thermal widths over a range of temperatures using the effects of the full imaginary potential with NRQCD correction terms.  By plotting the binding energy and thermal width curves, we investigate the dissociation temperatures of various charmonium and bottomonium states. We further study their survival probabilities and nuclear modification factor.

The remainder of this paper is organized as follows. Sec. \ref{Re potential} introduces the real part of the heavy quark-antiquark potential, followed by the thermal NRQCD terms. Sec. \ref{Im potential} introduces the imaginary part of the potential caused by Landau damping, followed by the imaginary parts of the NRQCD terms as well a comparison of the imaginary part of the spin-spin potential in this work and the one calculated from lattice.
Sec. \ref{framework} discusses the framework used for obtaining the results, which includes the numerical implementation of solving the  Schr\"{o}dinger equation, acquisition of the wavefunctions, binding energies and widths, followed by a discussion of the cylindrically expanding fireball used to calculate the nuclear modification factor R$_{AA}$. 
Sec. \ref{results} presents and discusses the obtained results, namely the radial probability density, dissociation temperature, survival probabilities, and R$_{AA}$ for charmonium and bottomonium. We summarize our work in Sec. \ref{conclusion} and discuss the outlook and future prospects that can be pursued.

\section{Heavy quark-antiquark potential}
\label{Re potential}
In vacuum, the quarkonium is bound by the Cornell potential \cite{Brambilla2011Review}, which includes a Coulombic part for short-distance physics and a linear confining potential for long-distance physics. The linear part grows with distance, ensuring the quarks always remain confined, because at a certain separation the potential is energetic enough to produce another quark-antiquark pair, which then binds to the original quark and antiquark.
	\begin{equation}
		V_{\mathrm{vac}}(r)
		=
		-\frac{\alpha}{r}
		+\sigma r
		\label{eq:cornell}
	\end{equation}
where $\alpha \equiv C_F\,\alpha_s$, with $C_F = (N_c^2-1)/(2N_c) = 4/3$ the color factor of the color-singlet $Q\bar{Q}$ channel for $N_c$ =3 colors and $\alpha_s$ the strong coupling given below, and $\sigma$ is the string tension.

At a finite temperature, the longitudinal part of the gluon polarization tensor \cite{Laine2007},  $\Pi_{00}$, becomes massive. Thus, the longitudinal component of the gluon acquires a Debye mass m$_D(T)$. This Debye mass is calculated from hard thermal loops\cite{Laine2007}.
We put it in the Coulombic propagator in momentum space and Fourier transform it to go to position space and obtain a temperature-dependent Debye-screened potential. The imaginary part of the string contribution is prescription-dependent. There are a number of forms of such a temperature-dependent potential, and for our purposes we shall use the Karsch-Mehr-Satz \cite{Islam2020, Islam2021}

\begin{equation}
\begin{split}
V_{KMS}(r,T) ={}& -\frac{\alpha}{r}\left(1+m_D r\right)e^{-m_D r}\\
&+\frac{2\sigma}{m_D}\left(1-e^{-m_D r}\right) - \sigma r e^{-m_D r} 
\end{split}
\label{eq:screened_cornell}
\end{equation}

	where the temperature dependence comes from \cite{Laine2007} \begin{equation}
		m_D(T)
		=
		g(T)\,T
		\sqrt{\frac{N_c}{3}+\frac{N_f}{6}}
		\label{eq:debye_mass}
	\end{equation}  as calculated up to first order in the HTL approximation. In the medium, we consider all 3 quark colors and the flavors of the 3 lightest quarks. The dependence of the coupling $g$ on temperature can be found using the QCD Beta function, where we replace the renormalization scale $\mu$ with $2\pi T$ \cite{Brambilla2011Review}
	\begin{equation}
		g^2(T)
		=
		4\pi\alpha_s(T)
	\end{equation} 
	where $\alpha_s$ is the running coupling. At one-loop order, the coupling depends on the temperature in the following way \cite{Haque2014, Haque2025}
\begin{equation}
    \alpha_s(T)
    =
    \frac{12\pi}
    {(11N_c-2N_f)
    \ln\!\left(\dfrac{(2\pi T)^2}{\Lambda_{\rm QCD}^2}\right)}
    \label{eq:running_alpha}
\end{equation}
where $\Lambda_{\rm QCD} \approx 0.176 $  GeV, $N_c =3, N_f =3$.
	The Debye screening weakens the strength of the potential between the quark and antiquark. Beyond a certain point, it becomes so weak that the quark and antiquark barely feel each other's presence. Now we proceed to introduce terms obtained from NRQCD and add them to the KMS potential to formulate the full potential. Due to their $\mathcal{O}(\frac{1}{m_Q^2})$ suppression, we shall use them as perturbative corrections.

\subsection{Vector and Scalar nature of the potential}

The Coulombic part of the potential arises from the quark-gluon interaction 
\begin{equation}
    \mathcal{L}_{int} =-g\bar{\Psi}\gamma^{\mu}T^a\Psi A^a_\mu
\end{equation}
where the gluon field $A^a_\mu$  couples to a quark via a Lorentz 4-vector current. Therefore, its Lorentz structure is vectorial. At a finite temperature, we consider the screened vector potential
\begin{equation}
    V_V = -\frac{\alpha}{r}(1+ m_Dr)e^{-m_Dr}
\end{equation}
The string part represents the non-perturbative dynamics of QCD. Its linear nature dominates the large distance behavior of the full potential. The consideration of its Lorentz structure has been historically prescription-dependent. For our work, we will adopt the phenomenological prescription used by \cite{Brambilla2005, Patel2016} where the potential is explicitly split into a vector Coulombic part and scalar string part. We therefore shall treat the string part of our KMS potential as a scalar
\begin{equation}
    V_S = \dfrac{2\sigma}{m_D}(1-e^{-m_Dr})-\sigma re^{-m_Dr}
\end{equation}

\subsection{Thermal NRQCD corrections}
\label{Re nrqcd}

The KMS potential described in the previous subsection accounts for the
leading static interaction between the heavy quark and antiquark in a thermal
medium. While this potential incorporates Debye screening through the real
part of the heavy-quark interaction, it neglects relativistic and
spin-dependent interactions that naturally arise in the heavy-quark expansion.
For charmonium and bottomonium, where the heavy-quark velocity satisfies $v^2\sim0.3$ and $v^2\sim0.1$ respectively, these
corrections are not negligible and contribute to the fine structure of the
spectrum.

Within the framework of non-relativistic QCD (NRQCD), the heavy quark-antiquark
Lagrangian is expanded in powers of the inverse heavy-quark mass,
$\mathcal{O}(1/m_Q^2)$. 
The NRQCD Lagrangian up to order $\mathcal{O}(\frac{1}{m_Q^2})$ is given by
\begin{equation}
\begin{aligned}
\mathcal{L}_{\rm NRQCD}={}&
\Psi^\dagger\bigg[
iD_0+\frac{\mathbf{D}^2}{2m_Q}
+c_F\frac{g\boldsymbol{\sigma}\cdot\mathbf{B}}{2m_Q}
\\
&+\frac{c_D g}{8m_Q^2}
(\mathbf{D}\cdot\mathbf{E}
-\mathbf{E}\cdot\mathbf{D})
\\
&+i\frac{c_S g}{8m_Q^2}
\boldsymbol{\sigma}\cdot
(\mathbf{D}\times\mathbf{E}
-\mathbf{E}\times\mathbf{D})
\bigg]\Psi
\\[5pt]
&+\chi^\dagger\bigg[
iD_0-\frac{\mathbf{D}^2}{2m_Q}
-c_F\frac{g\boldsymbol{\sigma}\cdot\mathbf{B}}{2m_Q}
\\
&+\frac{c_D g}{8m_Q^2}
(\mathbf{D}\cdot\mathbf{E}
-\mathbf{E}\cdot\mathbf{D})
\\
&+i\frac{c_S g}{8m_Q^2}
\boldsymbol{\sigma}\cdot
(\mathbf{D}\times\mathbf{E}
-\mathbf{E}\times\mathbf{D})
\bigg]\chi 
\end{aligned}
\end{equation}
Here, $\Psi$ is the two-component heavy-quark field, $\chi$ is the two-component heavy-antiquark field, and the coefficients $c_F,c_D,c_S$ are Wilson coefficients obtained by matching NRQCD to full QCD. At tree level, the matching of Wilson coefficients gives $c_F =c_D = c_S =1$, and radiative corrections to these coefficients are neglected in the present work. 
The chromomagnetic operator proportional to $c_F$ generates
spin-dependent interactions, whereas the Darwin and
spin-orbit operators proportional to $c_D$ and $c_S$
provide additional relativistic corrections. The
quark-antiquark potential is obtained by matching the
two-heavy-particle sector onto an effective Hamiltonian,
which, at order $\mathcal{O}(1/m_Q^2)$, contains the
Darwin, spin-spin, spin-orbit, and tensor interactions.

These contributions correspond to the familiar
Breit--Fermi corrections to the heavy-quark potential
\cite{Brambilla2005,EichtenFeinberg1981}.

After expansion of the Lagrangian terms, we arrive at the vacuum forms for these terms, which can be added to the Cornell potential. 
\begin{equation}
\begin{aligned}
V_{\rm NRQCD}(r) ={}&
\frac{1}{4m_Q^2}\nabla^2 V_V(r)
\\[4pt]
&+\frac{1}{2m_Q^2r}
\left[
3\frac{dV_V}{dr}
-\frac{dV_S}{dr}
\right]
\mathbf L\cdot\mathbf S
\\[4pt]
&+\frac{1}{3m_Q^2}
\left[
\frac{1}{r}\frac{dV_V}{dr}
-\frac{d^2V_V}{dr^2}
\right]S_{12}
\\[4pt]
&+\frac{2}{3m_Q^2}
\nabla^2V_V(r)\,
\mathbf S_1\cdot\mathbf S_2 .
\end{aligned}
\end{equation}
Since we are dealing with a thermal medium, we must consider finite temperature modifications to each of these vacuum NRQCD terms before we can add them to the KMS potential.

 In the present work, we employ a phenomenological
vector-scalar decomposition of the  KMS potential,
identifying the screened Coulombic contribution with a
Lorentz-vector interaction and the screened confining
contribution with a Lorentz-scalar interaction. This
prescription allows us to construct the corresponding
Breit--Fermi interactions while retaining the
temperature dependence through the Debye screening mass.
The resulting relativistic corrections are subsequently
treated perturbatively.

\subsubsection*{Darwin interaction}

The Darwin interaction originates from the Foldy--Wouthuysen reduction of the
Dirac Hamiltonian  and represents a relativistic correction associated with
the Zitterbewegung of the heavy quark \cite{FoldyWouthuysen1950}. Physically, it modifies the
short-distance behavior of the interaction and is therefore most important
for compact $S$-wave quarkonium states whose wavefunctions have significant
support near the origin.
It is proportional to the Laplacian of the vector part of the heavy quark-antiquark potential \cite{Brambilla2005}
\begin{equation}
    V_D(r,T)
 = \dfrac{1}{4m^2_Q}\nabla^2V_V(r,T)
 \label{darwin_def_real}
 \end{equation}

For the finite-temperature screened vector interaction, the Darwin
contribution becomes

\begin{equation}
V_D(r,T)=
\frac{\pi{\alpha}}{m_Q^2} \delta^{(3)}(\mathbf r)
+\frac{{\alpha} m_D^2}{4m_Q^2}
\frac{(1-m_Dr)e^{-m_Dr}}{r}.
\label{eq:darwin_main}
\end{equation}

The first term is the familiar contact interaction that survives in the
vacuum limit, while the second term is generated entirely by Debye screening.

\subsubsection*{Hyperfine interaction}

The hyperfine interaction couples the spins of the heavy quark and antiquark
and is responsible for the spin-spin splitting between vector and
pseudoscalar quarkonium states \cite{Brambilla2005,EichtenFeinberg1981,Hiller1982}: 
\begin{equation}
V_{SS}(r,T)
=
\frac{2}{3m_Q^2}
\nabla^2V_V(r,T)
\,
\mathbf S_1\cdot\mathbf S_2.
\label{eq:app_ss_general}
\end{equation}

Since it depends directly on the Laplacian of
the vector potential, it is particularly sensitive to the short-distance
structure of the interaction.

At finite temperature, the hyperfine contribution is

\begin{equation}
V_{\rm SS}(r,T)
=
\frac{2\alpha}{3m_Q^2}
\left[
4\pi\delta^{(3)}(\mathbf r)
+
e^{-m_Dr}
\left(
\frac{m_D^2}{r}-m_D^3
\right)
\right]
\mathbf S_1\cdot\mathbf S_{2}
\label{hyperfine_real}
\end{equation}

The first term reproduces the familiar Fermi contact interaction in vacuum,
while the second represents a finite-range screening correction induced by
the thermal medium. 

\subsubsection*{Spin--orbit interaction}

The spin--orbit interaction couples the orbital angular momentum of the
quark-antiquark pair with their total spin and is responsible for the fine
structure of states with nonzero orbital angular momentum. Consequently,
this interaction has no effect on the $S$-wave states but plays an important
role for the $\chi_c$ family of charmonium states.
It depends on both the Coulomb and string parts of the potential \cite{Brambilla2005,EichtenFeinberg1981,Hiller1982}
\begin{equation}
V_{LS}(r,T)
=
\frac{1}{2m_Q^2r}
\left[
3\frac{dV_V}{dr}
-
\frac{dV_S}{dr}
\right]
\mathbf L\cdot\mathbf S.
\label{eq:app_ls_general}
\end{equation}

After evaluating the derivatives of the screened vector and scalar
components of the KMS potential, the finite-temperature spin--orbit
interaction is

\begin{equation}
\begin{aligned}
V_{LS}(r,T) = \frac{e^{-m_Dr}}{2m_Q^2r}
\Bigg[
&3{\alpha}\left(
\frac{1}{r^2}+\frac{m_D}{r} + m_D^{2}
\right)\\
&-\sigma (1 + m_D r)
\Bigg]\mathbf L\cdot\mathbf S .
\end{aligned}
\label{eq:spinorbit_main}
\end{equation}

The Coulombic and confining contributions enter with opposite signs because
of their different Lorentz structures. At finite temperature, the exponential
screening suppresses both contributions at large distances, leading to a
progressive reduction of the spin--orbit splitting as the plasma
temperature increases.

\subsubsection*{Tensor interaction}

The tensor interaction is another spin-dependent correction generated by the
vector part of the heavy-quark interaction. Unlike the spin--orbit term, it
depends on the orientation of the quark and antiquark spins relative to the
interquark axis and therefore contributes to the splitting among the
different $P$-wave states.
The tensor interaction is particularly sensitive to the radial structure
of the central potential and is given by \cite{Brambilla2005,EichtenFeinberg1981,Hiller1982}
\begin{equation}
V_T
=
\frac{1}{3m_Q^2}
\left(\frac{1}{r}\frac{dV_{\rm V}}{dr}
-
\frac{d^2V_{\rm V}}{dr^2}
\right)S_{12}
\end{equation}

where 
\begin{equation}
S_{12}
=
3(\bm S_1\cdot\hat{\bm r})
(\bm S_2\cdot\hat{\bm r})
-
\bm S_1\cdot\bm S_2
\label{real_tensor}
\end{equation}
For the screened potential, the tensor interaction becomes

\begin{equation}
V_T(r,T)=
\frac{\alpha e^{-m_Dr}}{3m_Q^2}
\left(
\frac{3}{r^3}
+\frac{3m_D}{r^2}
+\frac{2m_D^2}{r} + m_D^{3}
\right)S_{12}
\label{eq:tensor_main}
\end{equation}

The additional powers of the Debye mass arise
from differentiating the screened Coulomb interaction and therefore vanish in
the zero-temperature limit. As screening becomes stronger, the tensor
interaction is progressively suppressed at large separations.

\subsubsection*{NRQCD terms}

Combining the Darwin, spin--orbit, tensor, and hyperfine interactions gives
the complete $\mathcal{O}(1/m_Q^2)$ correction to the KMS potential,
\begin{widetext}
\begin{equation}
\begin{aligned}
V_{\mathrm{NRQCD}}={}&
\frac{\pi\alpha}{m_Q^2}\delta^{(3)}(\mathbf{r})
+\frac{\alpha m_D^2}{4m_Q^2}
\frac{(1-m_Dr)e^{-m_Dr}}{r}
\\
&+
\frac{2\alpha}{3m_Q^2}
\left[
4\pi\delta^{(3)}(\mathbf{r})
+\frac{m_D^2(1-m_Dr)}{r}\,e^{-m_Dr}
\right]
\mathbf{S}_1\cdot\mathbf{S}_2
\\
&+
\frac{e^{-m_Dr}}{2m_Q^2r}
\left[
3\alpha
\left(
\frac{1}{r^2}+\frac{m_D}{r}+m_D^2
\right)
-\sigma(1 + m_D r)
\right]
\mathbf{L}\cdot\mathbf{S}
\\
&+
\frac{\alpha\,e^{-m_Dr}}{3m_Q^2}
\left(
\frac{3}{r^3}
+\frac{3m_D}{r^2}
+\frac{2m_D^2}{r}
+m_D^3
\right)S_{12}
\end{aligned}
\label{eq:NRQCD_potential}
\end{equation}
\end{widetext}

\begin{figure}
    \centering
    \includegraphics[width=1\linewidth]{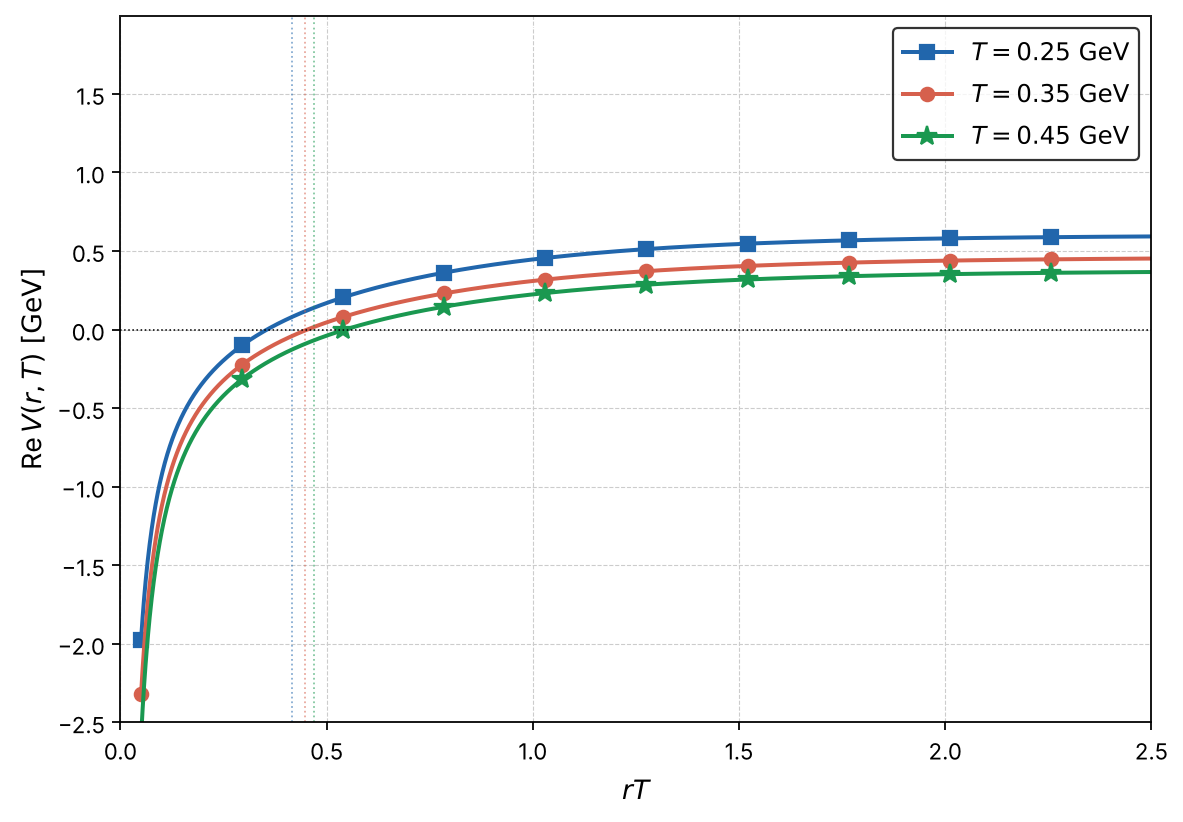}
    \caption{Real (KMS + NRQCD) Heavy Quark-Antiquark Potential for $J/\psi$ vs $rT$ at different temperatures $T = 0.25,\ 0.35,\ 0.45 $ GeV}
    \label{fig:ReV_c}
\end{figure}

\begin{figure}
    \centering
    \includegraphics[width=1\linewidth]{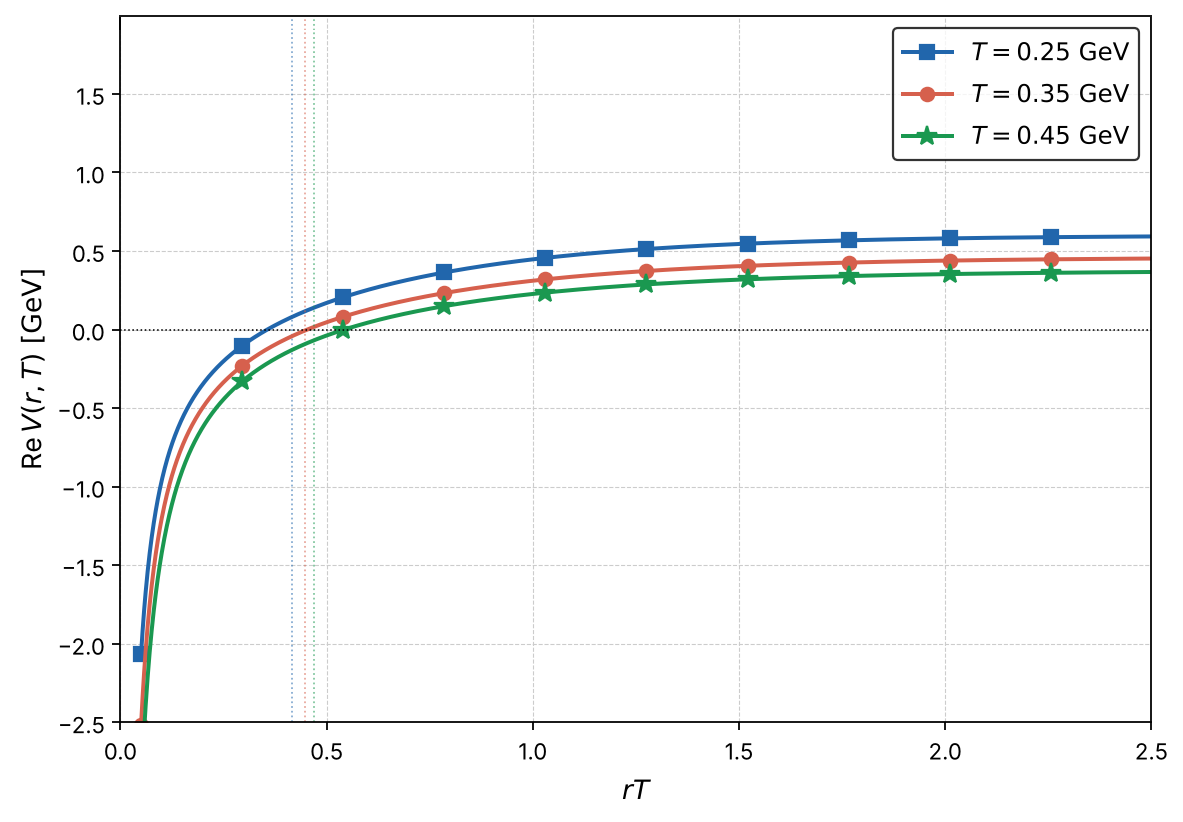}
    \caption{Real (KMS +NRQCD) Heavy Quark-Antiquark Potential for $\Upsilon(1S)$ vs $rT$ at different temperatures $T = 0.25,\ 0.35,\ 0.45 $ GeV}
    \label{fig:ReV_b}
\end{figure}

The real part of the full heavy quark-antiquark potential is plotted against $rT$ at different temperatures in Figs. \ref{fig:ReV_c} and \ref{fig:ReV_b}.

Eq.\ref{eq:NRQCD_potential} retains the full temperature dependence
through the Debye mass and represents the leading relativistic correction to
the screened heavy-quark interaction within the NRQCD framework. The detailed
derivation of each Breit--Fermi contribution, including the intermediate
steps at finite temperature and the recovery of the zero-temperature Breit--
Fermi potential in the limit $m_D\rightarrow0$, is presented in
Appendix~A.

\section{Imaginary parts of the heavy quark-antiquark potential}
\label{Im potential}

At finite temperature, the heavy quark--antiquark interaction acquires an
imaginary component as a consequence of interactions between the exchanged
gluons and the thermal medium. The complex potential can be written as
\begin{equation}
V(r,T)
=
{\rm Re} V(r,T)
+
i {\rm Im} V(r,T).
\end{equation}
The imaginary part gives rise to a thermal decay width of a quarkonium
state through
\begin{equation}
\Gamma(T)
=
-2 \langle\mathrm{Im V}(r,T)\rangle
\label{thermal_decay_width_definition}
\end{equation}

In the present treatment, the imaginary part of the potential consists of
the Landau-damping contribution to the central interaction together with
the imaginary parts of the relativistic NRQCD corrections as well as the imaginary part due to the string contribution of the potential. In particular,
we consider the Darwin, hyperfine, spin--orbit, and tensor interactions.

\subsection{Imaginary part due to Landau Damping}

The appearance of a finite thermal width cannot be explained by the real part of the heavy-quark potential alone. While Debye screening weakens the binding energy of the quarkonium, interactions with the thermal constituents of the quark--gluon plasma introduce an imaginary component to the potential, giving the bound state a finite lifetime. Within the weak-coupling limit of potential NRQCD, two mechanisms dominate this imaginary contribution: Landau damping and gluodissociation \cite{Brambilla2008, Brambilla2011}. Gluodissociation deals with color singlet-to-octet transitions. Landau damping dominates when $E_b \ll m_D$, and gluodissociation dominates when $E_b \gg m_D$. In our range, $E_b \approx 0.1$ -$0.3$ GeV and $m_D \approx 0.6$ -$1$ GeV, so we are in the Landau-damping regime and we will not consider gluodissociation. For $\Upsilon(1S)$, however, $E_b \gtrsim m_D$ for $T \lesssim 0.3$~GeV, where gluodissociation is expected to contribute appreciably. In this work we restrict ourselves to the width obtained from the complex potential and leave gluodissociation, including its NRQCD corrections, to future work. The widths obtained here are therefore lower bounds, particularly for $\Upsilon(1S)$, and the corresponding survival probabilities and $R_{AA}$ upper bounds. Since the KMS and NRQCD results are computed with the same width mechanisms, their comparison isolates the effect of the relativistic corrections.
However the effects we neglected might still persist and therefore we plan to pursue it in future works.
	
Thermal quarks and gluons can have inelastic scattering with space-like gluons in the medium. This gives rise to Landau damping. It is a mechanism that occurs when propagating waves supported by an ensemble of particles are damped due to interaction with the motion of the individual particles of the wave.  Since in the QGP, thermal particles can absorb momentum from the quarkonia, it causes damping, implying that thermal effects generate a finite width.\\

The process is caused by the exchange of a virtual gluon.
The Coulombic part of the finite-temperature potential develops an
imaginary contribution due to Landau damping of the exchanged gluon.
Starting from the HTL-resummed longitudinal propagator, its static
imaginary part is
\begin{equation}
{\rm Im}D_R^{00}(\omega,k)
=
-\frac{\pi m_D^2\omega}
{2k(k^2+m_D^2)^2}
+{\cal O}(\omega^3)
\label{static_imaginary}
\end{equation}

where $m_D$ denotes the Debye screening mass. The corresponding
coordinate-space contribution is
\begin{equation}
{\rm Im}V_{LD}(r,T)
=
-C_F\alpha_s T\phi(m_Dr),
\label{eq}
\end{equation}
where
\begin{equation}
\phi(x)
=
2\int_0^\infty dz
\frac{z}{(1+z^2)^2}
\left[
1-\frac{\sin(zx)}{zx}
\right].
\label{eq}
\end{equation}
The function $\phi(x)$ characterizes the efficiency with which the thermal medium absorbs the exchanged gluon. It satisfies
	
	\[
	\phi(0)=0,
	\qquad
	\phi(\infty)=1,
	\]
	
	indicating that compact quarkonium states are only weakly affected, whereas spatially extended states experience substantial decoherence.\\
For a Cornell-type interaction, the central potential also contains a
string contribution. The corresponding imaginary part can be written as
\begin{equation}
{\rm Im} V_{\rm str}(r,T)
=
-\frac{2\sigma T}{m_D^2}
\varphi(m_Dr),
\label{eq}
\end{equation}
where $\sigma$ is the string tension and
\begin{equation}
\varphi(x)
=
2\int_0^\infty dz
\frac{1}{z(1+z^2)^2}
\left[
1-\frac{\sin(zx)}{zx}
\right].
\label{eq}
\end{equation}
Thus, defining
\begin{equation}
x=m_Dr,
\qquad
A=C_F\alpha_sT,
\qquad
B=\frac{2\sigma T}{m_D^2}
\end{equation}
the imaginary part of the potential becomes
\begin{equation}
{\rm Im}V_{LD + Str}(r,T)
=
-A\phi(x) -B\varphi(x)
\label{cornell_central_potential}
\end{equation}

Most studies utilize only the imaginary part due to the Coulombic interaction. The lattice is especially handy for real-time Wilson-loop correlators \cite{Laine2007, Laine2007Lattice}. We shall use quadrature to directly approximate the imaginary potential at any given temperature and Debye mass.

\subsection{Imaginary NRQCD corrections}
\label{Im nrqcd}

The relativistic corrections to the heavy-quark potential are generated by derivatives of
 the central interaction. Consequently, each of the derivative-dependent terms
acquires a corresponding imaginary part. 

\subsubsection{Darwin interaction}

The Darwin interaction is given by
\begin{equation}
V_{D}=\frac{1}{4m_{Q}^{2}}\nabla^{2}V_{V}.
\label{darwin_def_for_im}
\end{equation}
Here the imaginary part of the vector part of the potential comes out to be the Landau Damping contribution. Though the whole Coulomb part of the KMS potential contains an additional term to the general real part of the screened Yukawa potential, in this work we shall only consider the imaginary part arising from the Yukawa potential which leads to the familiar Landau damping term we have derived above.

Therefore,
\begin{equation}
\mathrm{Im}\,V_{D}=\frac{1}{4m_{Q}^{2}}\nabla^{2}\,\mathrm{Im}\,V_{LD}.
\end{equation}
Using
\begin{equation}
\nabla^{2}f(r)=\frac{d^{2}f}{dr^{2}}+\frac{2}{r}\frac{df}{dr},
\end{equation}
together with $x=m_{D}r$, we obtain
\begin{equation}
\nabla^{2}F(x)=m_{D}^{2}\left[F''(x)+\frac{2}{x}F'(x)\right].
\end{equation}
Hence,
\begin{equation}
\mathrm{Im}\,V_{D}(r,T)=-\frac{A\,m_{D}^{2}}{4m_{Q}^{2}}
\left[\phi''(x)+\frac{2}{x}\phi'(x)\right].
\end{equation}

\subsubsection{Hyperfine interaction}

The hyperfine interaction is
\begin{equation}
V_{\mathrm{SS}}=\frac{2}{3m_{Q}^{2}}\nabla^{2}V_{V}\,\mathbf{S}_{1}\cdot\mathbf{S}_{2}.
\label{hyperfine_im}
\end{equation}
Its imaginary part is therefore
\begin{equation}
\;\mathrm{Im}\,V_{\mathrm{SS}}(r,T)=-\frac{2A\,m_{D}^{2}}{3m_{Q}^{2}}
\left[\phi''(x)+\frac{2}{x}\phi'(x)\right]\mathbf{S}_{1}\cdot\mathbf{S}_{2}\;
\end{equation}
For a state with total spin $S$,
\begin{equation}
\mathbf{S}_{1}\cdot\mathbf{S}_{2}=\frac{1}{2}\left[S(S+1)-\frac{3}{2}\right].
\end{equation}

\subsubsection{Spin--orbit interaction}

The spin--orbit interaction is
\begin{equation}
V_{LS}=\frac{1}{2m_{Q}^{2}r}\left[3\frac{dV_{V}}{dr}-\frac{dV_{S}}{dr}\right]
\mathbf{L}\cdot\mathbf{S}.
\end{equation}
Since
\begin{equation}
\frac{d}{dr}\mathrm{Im}\,V_{V}=-m_{D}A\phi'(x),\qquad
\frac{d}{dr}\mathrm{Im}\,V_{S}=-m_{D}B\varphi'(x),
\end{equation}
the imaginary part becomes
\begin{equation}
\;\mathrm{Im}\,V_{LS}(r,T)=-\frac{m_{D}^{2}}{2m_{Q}^{2}}\,\frac{1}{x}
\left[3A\phi'(x)-B\varphi'(x)\right]\mathbf{L}\cdot\mathbf{S}\;
\end{equation}
For a state with definite $(L,S,J)$,
\begin{equation}
\mathbf{L}\cdot\mathbf{S}=\frac{1}{2}\left[J(J+1)-L(L+1)-S(S+1)\right].
\end{equation}

\subsubsection{Tensor interaction}

The imaginary part of the tensor interaction is
\begin{equation}
\mathrm{Im}\,V_{T}=\frac{1}{3m_{Q}^{2}}\left[\frac{1}{r}\frac{d}{dr}-\frac{d^{2}}{dr^{2}}\right]
\mathrm{Im}\,V_{LD}\,S_{12}.
\label{imaginary_tensor}
\end{equation}
Using $x=m_{D}r$, this gives
\begin{equation}
\operatorname{Im} V_T =
\frac{A m_D^2}{3m_Q^2}
\left[
\phi''(x)-\frac{\phi'(x)}{x}
\right] S_{12}
\label{eq:imT}
\end{equation}
The string component of the finite-temperature
central potential is a Lorentz scalar, and therefore contributes to the imaginary central
and spin--orbit interactions only. The Darwin, hyperfine, and tensor terms are generated
by the vector component alone and are controlled entirely by the combinations
\begin{equation}
\phi''(x)+\frac{2}{x}\phi'(x)
\quad\text{and}\quad
\phi''(x)-\frac{\phi'(x)}{x}.
\end{equation}
  
\subsection{Total imaginary potential}

\begin{figure*}[t]
    \centering
    \begin{minipage}{0.48\textwidth}
        \centering
        \includegraphics[width=\linewidth]{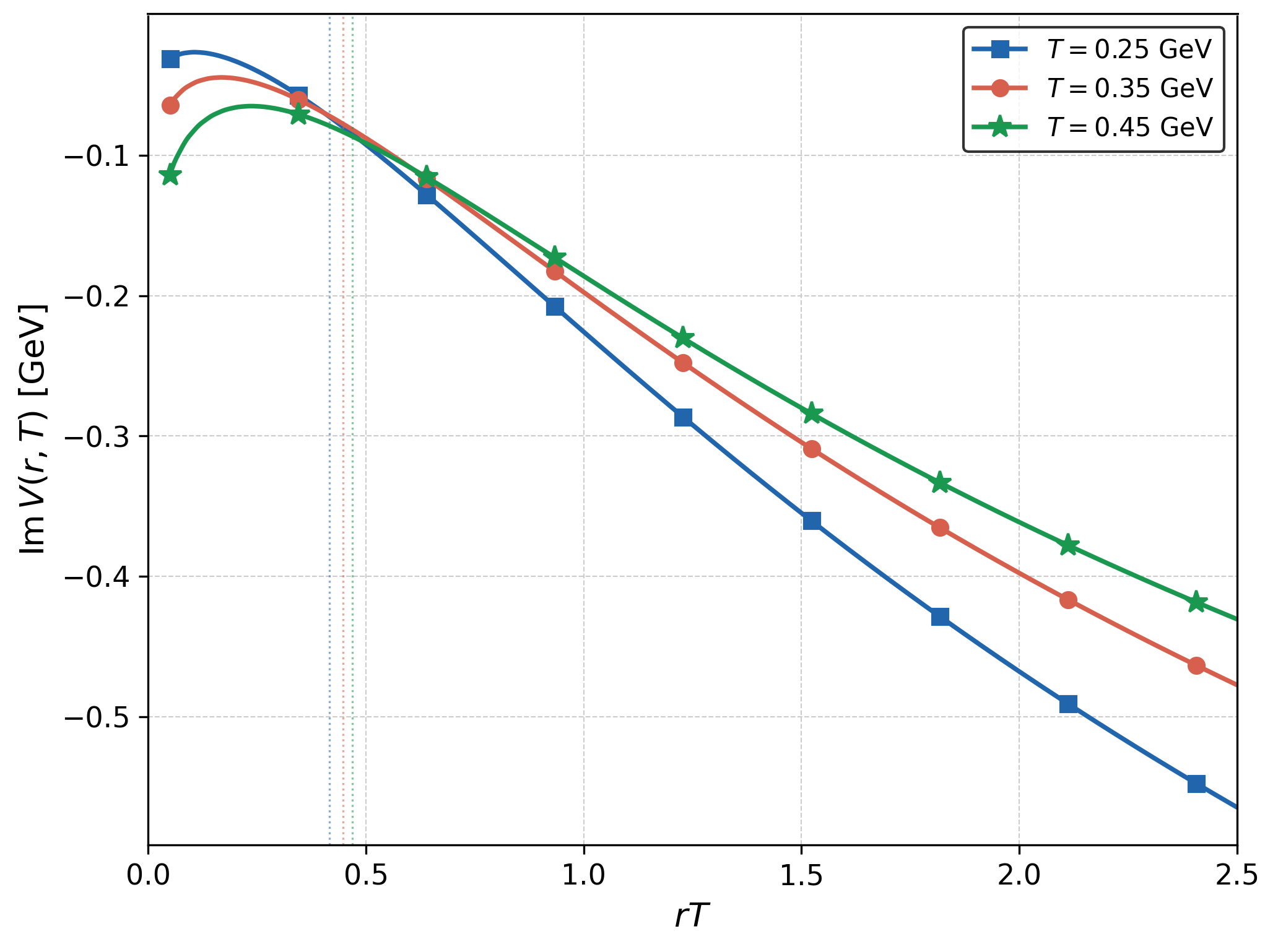}
        \caption{Full imaginary potential for $J/\psi$ versus $rT$ at
        $T=0.25,\ 0.35,\ 0.45$ GeV.}
        \label{fig:ImV_c}
    \end{minipage}
    \hfill
    \begin{minipage}{0.48\textwidth}
        \centering
        \includegraphics[width=\linewidth]{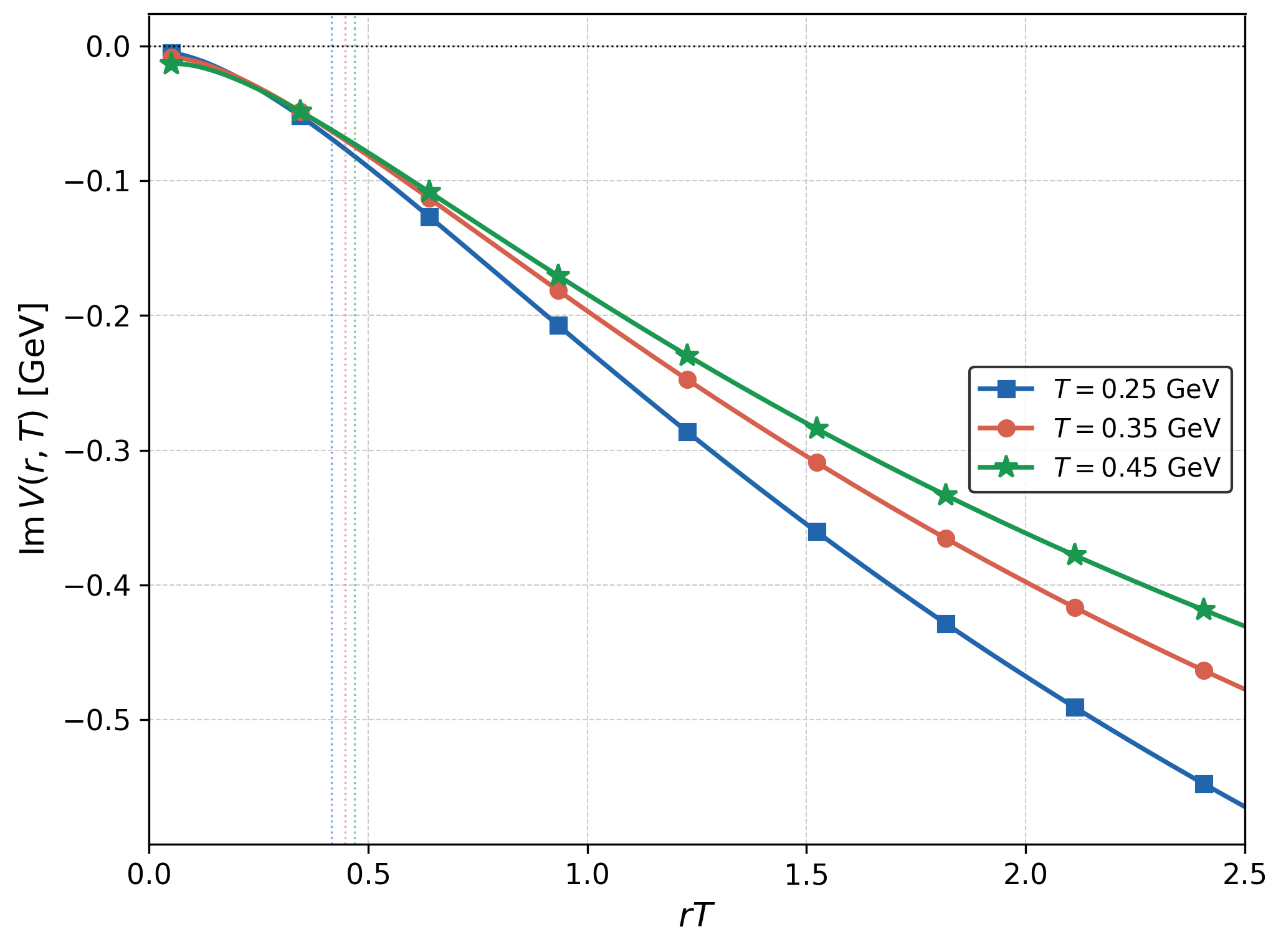}
        \caption{Full imaginary potential for $\Upsilon(1S)$ versus $rT$ at
        $T=0.25,\ 0.35,\ 0.45$ GeV.}
        \label{fig:ImV_b}
    \end{minipage}
\end{figure*}

Collecting the central and NRQCD contributions, the imaginary part of the heavy
quark--antiquark potential can be expressed as
\begin{widetext}
\begin{equation}
\begin{aligned}
\mathrm{\rm Im}V_{Total}(r,T)=\;&-A\phi(x){-B\varphi(x)}\\
&-\frac{A\,m_{D}^{2}}{{4}m_{Q}^{2}}\left[\phi''+\frac{2\phi'}{x}\right]
-\frac{2A\,m_{D}^{2}}{3m_{Q}^{2}}\left[\phi''+\frac{2\phi'}{x}\right]
\mathbf{S}_{1}\cdot\mathbf{S}_{2}\\
&{-\frac{m_{D}^{2}}{2m_{Q}^{2}}\,\frac{3A\phi'-B\varphi'}{x}}\,\mathbf{L}\cdot\mathbf{S}
+\frac{A\,m_{D}^{2}}{{3}m_{Q}^{2}}\left[\phi''-\frac{\phi'}{x}\right]S_{12},
\end{aligned}
\label{eq:imtotal}
\end{equation}
\end{widetext}
where all functions and their derivatives are evaluated at $x=m_{D}r$.
The behavior of this potential with respect to $rT$ at different temperatures can be seen in Figs. \ref{fig:ImV_c} and \ref{fig:ImV_b}. 

In the present work, the integrals defining $\phi(x)$ and $\varphi(x)$ were evaluated
numerically using adaptive quadrature for each value of $m_{D}(T)r$. The resulting
functions were interpolated over the radial grid before performing the expectation value
with the numerically calculated singlet wavefunctions obtained from the finite-difference
solution of the Schr\"odinger equation.

\subsection{Imaginary spin potential }

We compare the imaginary part of our spin-spin interaction with the data generated for the spin-spin interaction on the lattice by Bala et al. \cite{Bala2026}. Their work studies the spin interaction of a heavy quark-antiquark system by extracting the imaginary part non-perturbatively using lattice techniques, in the deconfined
phase of quenched QCD at $T = 0.47 $ GeV . 
Since they plot the full imaginary potential, i.e., the static + the spin part for both the vector and pseudoscalar quarkonium, we extract the sole contribution of the imaginary part of the spin-spin potential by the difference between the pseudoscalar and vector channels. To make sure our potential is compared with the lattice potential in the quenched limit, we set $N_f=0$ for the Debye mass calculation at $T = 0.47 $ GeV as well as $\alpha_s$ .
The hyperfine term is the coefficient of $S_1\cdot S_2$, and the channel difference gives it directly. Writing the lattice potential $\mathrm{Im}V_{Lat}(r)$ as
\begin{equation}
\mathrm{Im}V_{Lat}(r,T)
=
\mathrm{Im}V_{static}(r,T)
+
\mathrm{Im}V_{SS}(r,T)\,\mathbf{S}_1\cdot\mathbf{S}_2,
\end{equation}
where $\mathrm{Im}V_{static}(r)$ is the static imaginary potential obtained in the lattice. The two channels have \begin{align}
\left\langle \mathbf{S}_1\cdot\mathbf{S}_2 \right\rangle_{Vec}
&=+\frac{1}{4},\\
\left\langle \mathbf{S}_1\cdot\mathbf{S}_2 \right\rangle_{PS}
&=-\frac{3}{4}.
\end{align} Therefore, the difference between the two channels directly gives the spin-spin potential:
\begin{align}
\mathrm{Im} V_{\mathrm{Vec}}-\mathrm{Im} V_{\mathrm{PS}}
&=
\left[\frac{1}{4}-\left(-\frac{3}{4}\right)\right]
\mathrm{Im}V_{\mathrm{SS}}(r,T)
\nonumber\\
&=\mathrm{Im}V_{\mathrm{SS}}(r,T).
\end{align}
\begin{figure}
    \centering
    \includegraphics[width=1\linewidth]{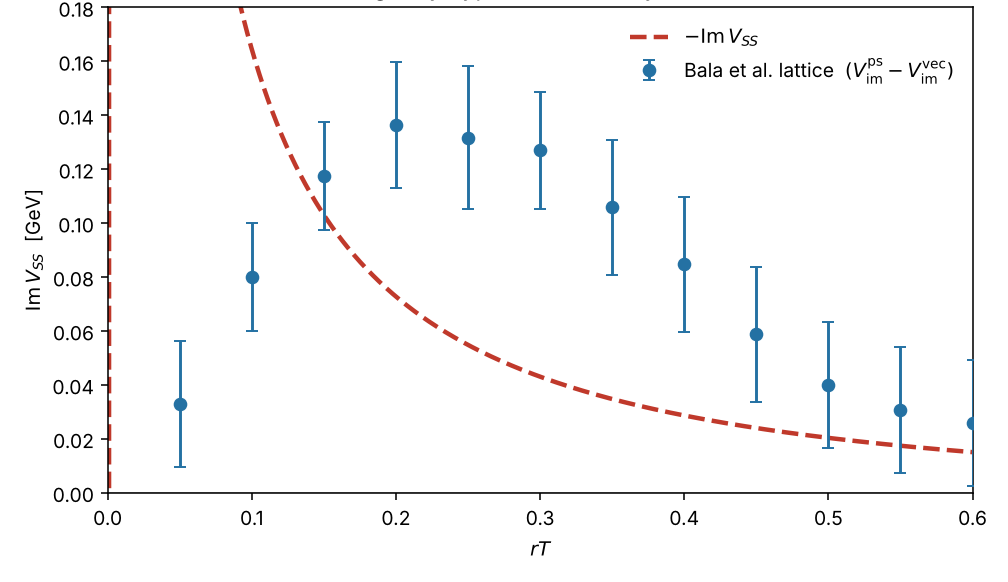}
    \caption{Comparison of the negative imaginary part of the hyperfine term with the lattice-simulated imaginary spin-dependent potential extracted by the difference between contributions of the full imaginary potential from pseudoscalar and vector channels in \cite{Bala2026} for charmonium}
    \label{fig:ImV_SS_c}
\end{figure}
\begin{figure}
    \centering
    \includegraphics[width=1\linewidth]{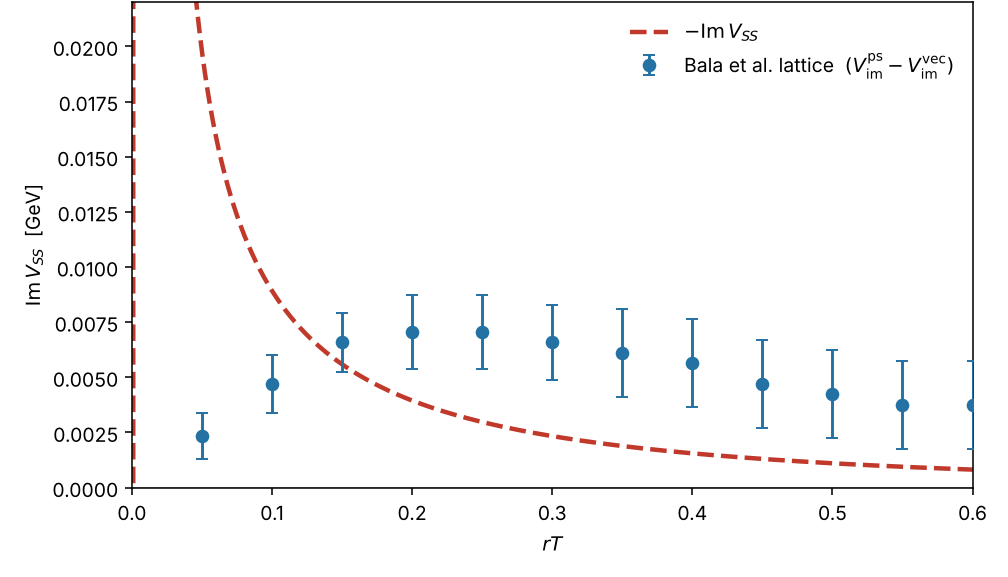}
    \caption{Comparison of the negative imaginary part of the hyperfine term with the lattice-simulated imaginary spin-dependent potential extracted by the difference between contributions of the full imaginary potential from pseudoscalar and vector channels in \cite{Bala2026} for bottomonium}
    \label{fig:ImV_SS_b}
\end{figure}
To match with the sign convention of \cite{Bala2026} we compare the negative of $\mathrm{Im} V_{SS}$ with the lattice obtained spin dependent potential. As can be seen in Fig. \ref{fig:ImV_SS_c}, for charmonium the hyperfine term diverges at the origin, while the lattice spin-dependent potential starts out from zero, peaks at 0.14 GeV around $rT= 0.25$  and then decreases with a tail that mimics the shape of this work's hyperfine term while being larger in magnitude.
A similar trend can be seen for bottomonium in Fig. \ref{fig:ImV_SS_b}, with a peak at $7 \times 10^{-3}$ GeV, a much lower value due to the heavier mass suppression, around $rT= 0.2$, followed by a decreasing tail which is also larger in magnitude than our hyperfine term.
Our $\mathrm{Im} V_{SS}$ is proportional to $\nabla^2 \mathrm{Im V_V}$, which involves the Landau function $\phi(x)$; for small x, $\phi(x) \sim (x^2/3) \mathrm{ln}(1/x)$ , so $\phi''(x) + 2\phi'(x)/x \sim 2 \mathrm{ln}(1/x)$, i.e. a logarithmic divergence as $r\to 0$. On the lattice, the spin-spin interaction is treated as a purely dipolar effect with no short-distance Coulombic enhancement; hence, their curve starts from zero.

\section{Framework}
\label{framework}
\subsection{Numerical Implementation}
We begin by solving the radial Schrödinger equation for the KMS potential using the finite difference method \cite{Dong2022}. Assuming spherical symmetry of the interaction potential, the radial equation is given by
\begin{equation}
\left[
-\frac{1}{2\mu}\frac{d^2}{dr^2}
+\frac{\ell(\ell+1)}{2\mu r^2}
+V_{\rm KMS}(r,T)
\right]
u_{n\ell}(r)
=
E_{n\ell}(T)
u_{n\ell}(r),
\label{eq:radial_schrodinger}
\end{equation}
where $\mu=m_Q/2$ is the reduced mass of the heavy quark--antiquark pair, $\ell$ denotes the orbital angular momentum quantum number, and $E_{n\ell}(T)$ represents the corresponding energy eigenvalue and $u_{nl}$ is the corresponding reduced radial wavefunction. The radial eigenfunctions and eigenenergies obtained from this calculation are subsequently used to evaluate the binding energies and thermal widths.

For the numerical implementation, the radial coordinate is discretized using 4000 equally spaced points over the interval $r\in[2\times10^{-4},3.16]$ fm, corresponding to a lattice spacing of approximately $7.9\times10^{-4}$ fm. The $J/\psi$ and $\psi(2S)$ states are identified with the ground and first excited radial eigenstates, respectively, for $\ell=0$, while the $P$-wave states are obtained from the corresponding eigenstates with $\ell=1$.

The binding energy of the $i$-th eigenstate at temperature $T$ is defined relative to the asymptotic value of the KMS potential:
\begin{equation}
E_{\rm bind}^{(i)}(T)
=
V_{\rm KMS}(\infty,T)-E_i(T),
\label{eq:binding_energy}
\end{equation}
where $V_{\rm KMS}(\infty,T)$ denotes the continuum threshold and $E_i(T)$ is the energy eigenvalue of the corresponding state. The thermal width is calculated by evaluating the expectation value of the imaginary part of the interaction potential using the radial wavefunctions obtained from the Schrödinger equation.

We determine the dissociation temperature by examining the temperature dependence of twice the binding energy and the thermal width. Specifically, $T_D$ is identified from the intersection of $2E_{\rm bind}(T)$ and $\Gamma(T)$, following the adopted dissociation criterion\cite{Haque2026}.

To investigate the effects of relativistic corrections, we subsequently incorporate the NRQCD contributions perturbatively. Their real parts are included as corrections to the binding energy, while the imaginary contributions are added to the Landau-damping imaginary potential when evaluating the thermal width. The resulting temperature-dependent binding energies and widths are then used to determine the corresponding dissociation temperatures, allowing us to quantify the modifications induced by NRQCD corrections.

The numerical values of the parameters we use are given in Table \ref{tab:parameters}
\begin{table}[ht]
\centering
\begin{tabular}{lc}
\hline
Parameter & Value \\
\hline
$\sigma$ & $0.18~\mathrm{GeV}^2$ \\
$m_c$ & $1.55~\mathrm{GeV}$ \\
$m_b$ & $4.73~\mathrm{GeV}$ \\
$N_c$ & 3 \\
$N_f$ & 3 \\
$\Lambda_{QCD}$ & $0.176~\mathrm{GeV}$ \\
\hline
\end{tabular}
\caption{Model parameters used in the quarkonium calculations.
The value of $\sigma$ is adopted from Ref.~\cite{Haysak2005}, the heavy quark masses are fixed using $m_c = m_{J/\psi}/2$ and $m_b =  m_{\Upsilon(1S)}/2$  using PDG masses \cite{PDG2024} }
\label{tab:parameters}
\end{table}

	Since the Darwin and Hyperfine terms contain delta functions, we evaluate the wavefunction at the origin via interpolation. Since we obtain the numerical reduced radial wavefunction $u(r) = r\mathrm{R}(r) $ where $\mathrm{R}(r)$ is the radial wavefunction, we shall use 
    \begin{equation}
     \frac{|\mathrm{R}(0)|^2}{4\pi}
        \end{equation}
to obtain contributions due to the delta function. This is only valid for S-wave states.

\subsection{ Cylindrical fireball with longitudinal Bjorken and transverse expansion for survival probability}
	
	To relate the calculated thermal decay widths to experimentally observable quarkonium suppression, the evolution of the quark--gluon plasma is modeled using Bjorken's boost-invariant longitudinal expansion \cite{Bjorken1983}. Assuming local entropy conservation, the temperature decreases with proper time according to
	
	\begin{equation}
		T(\tau)=T_0\left(\frac{\tau_0}{\tau}\right)^{1/3},
		\label{eq:bjorken}
	\end{equation}
	
	where $T_0$ is the initial temperature of the plasma, $\tau_0$ is the thermalization time, and $\tau$ denotes the proper time. Throughout this work, we take $\tau_0=0.6~\mathrm{fm}$, while the values of $T_0$ for each collision centrality are listed in Table \ref{tab:centrality}.

    In a more realistic model, the plasma expands outwards in the radial direction \cite{ Vogt1999}. We model this as a cylinder of radius $R$($\tau$) that expands with time 
    \begin{equation}
        R(\tau) = R_0+ v_T(\tau-\tau_0)
    \end{equation}
	where $v_T$ = 0.4 is the expansion speed \cite{ HeinzSnellings2013}. $R_0$ is set by the collision geometry estimated from the number of participating nucleons\cite{ Loizides2015}. For Pb-Pb collisions (atomic mass A$_{Pb}$ =208)
    \begin{equation}
        R_0 = R_{Pb}\sqrt{\frac{N_{part}}{2A_{Pb}}}
    \end{equation}
    Using $R_{Pb}$ $\sim$ 7 fm, for the most central collisions (N$_{part}$ = 393),  $R_0$ $\sim$ 6.8 fm and for the most peripheral ones (N$_{part}$ = 23)  R$_0$ $\sim$ 1.6 fm.\\
    For entropy conservation in the cylinder \cite{ DuRapp2015}, entropy S $\propto$ T$^3\cdot$V where V = $\tau R(\tau)^2$ is the volume of the fireball.
    Setting this equal to its initial value, entropy conservation gives
\begin{equation}
    T^3(\tau)\,\tau\,R^2(\tau)
    =
    T_0^3\,\tau_0\,R_0^2.
\end{equation}

Solving for the temperature evolution, we obtain
\begin{equation}
    T(\tau)
    =
    T_0
    \left[
        \frac{\tau_0 R_0^2}
        {\tau R^2(\tau)}
    \right]^{1/3}.
\label{eq:new_bjorken}
\end{equation}
The values for the initial temperature $T_0$ were obtained from \cite{Sharma2024}.
This leads to faster cooling than in the one-dimensional Bjorken expansion, since the volume expands longitudinally and transversely simultaneously.

	The total thermal width obtained in the previous section
	depends explicitly on the instantaneous medium temperature. Consequently, as the plasma expands and cools, the decay width evolves continuously according to Eq. \ref{eq:new_bjorken}.
	
	The probability that a quarkonium state survives its passage through the medium
is obtained by integrating its dissociation rate over the lifetime of the plasma,
\begin{equation}
    S=\exp\left[-\int_{\tau_0}^{\tau_f}
    \Gamma_\mathrm{eff}\!\left(T(\tau)\right)d\tau\right].
    \label{eq:survival}
\end{equation} 
where we have used natural units $\hbar = c = k_B =$ 1, with $\tau$ converted to  $\mathrm{GeV}^{-1}$ using $\hbar c = 0.1973~\mathrm{GeV\,fm}$.
Eq. \ref{eq:survival} follows from the exponential attenuation of an
unstable quantum state whose decay rate varies with time. Here $\tau_0$ is the
thermalization time and $\tau_f$ is the time at which the local temperature
falls to $T_f$, the cutoff temperature below which the quarkonium–medium coupling is taken to be negligible. We choose $T_f = 190$~MeV \cite{Sharma2024}.
Since quarkonia are produced in hard scatterings, their initial distribution
follows the binary-collision density. We approximate the transverse profiles by those of two uniform hard spheres in a head-on collision \cite{Miller2007}, rescaled to the overlap radius $R_0$ so that $n_\mathrm{coll}(R)\propto 1-u$ where $u = \frac{R^2}{R_0^2}$. The
survival probability for a given centrality class is then the production-weighted
average
\begin{equation}
    \langle S\rangle=\frac{\int d^2R\;n_\mathrm{coll}(R)\,S(R)}
                          {\int d^2R\;n_\mathrm{coll}(R)}
    =\frac{\int_0^1 du\,(1-u)\,S(u)}{\int_0^1 du\,(1-u)} 
    \label{eq:S_avg}
\end{equation}

We assume that a quarkonium state dissociates at the rate given by its thermal width as long as the temperature exceeds
its dissociation temperature $T_D$; however, below it, the state is somewhat more stable. A common simplification, motivated by the threshold picture of sequential melting~\cite{KKS2006, DPS2001}, is to apply the width only above the dissociation temperature, defined by $\Gamma(T_D)=2E_b(T_D)$ 
\begin{equation}
    \Gamma_\mathrm{eff}(T)=\Gamma(T)\,\Theta\!\left(T-T_D\right).
    \label{eq:gamma_eff}
\end{equation}
We shall work with the assumption that even below its dissociation temperature, the quarkonium state is not entirely stable. We model this with a Boltzmann-like suppression of the width, with the excess binding $2E_b -\Gamma$ playing the role of an activation energy. The form interpolates continuously between the full width at $T_D$ and negligible dissociation for $T \ll T_D$. Since this choice is phenomenological, we will also show results for the $\Theta$ function as an upper bound on the nuclear modification factor.
\begin{equation}
\Gamma_{\mathrm{eff}}(T)=
\begin{cases}
\Gamma(T)\exp\left[-\dfrac{2E_b(T)-\Gamma(T)}{2T}\right],
& T<T_D,\\[8pt]
\Gamma(T), & T\geq T_D.
\end{cases}
\label{eq:decay_scheme}
\end{equation}
The integral in Eq. \ref{eq:survival} therefore uses the full decay width as long as $T> T_D$, following which the decay width itself begins to exponentially decrease as the state grows more stable at temperatures $T \ll T_D$. 
For each centrality class, the corresponding initial temperature $T_0$ determines the entire thermal history through Eq. \ref{eq:new_bjorken}. 
The temperature-dependent decay widths are evaluated at each time step, and the survival probability is obtained by numerically integrating Eq. \ref{eq:survival} until the medium cools below the dissociation regime. This procedure yields the survival probabilities presented in the following section.

\subsection{Nuclear Modification Factor from Feed-down Correction and prompt \texorpdfstring{$J/\psi$}{J/psi}}

The nuclear modification factor $R_{AA}$ for a given quarkonium state is defined as
\begin{equation}
R_{AA}(p_T,y)
=
\frac{1}{\langle N_{\rm coll}\rangle}
\frac{
\dfrac{d^2N_{AA}^{H}}{dp_T\,dy}
}{
\dfrac{d^2N_{pp}^{H}}{dp_T\,dy}
},
\end{equation}
 where the quantity in the numerator 

denotes the yield in nucleus--nucleus collisions, and  the one in the denominator 

is the corresponding yield in proton--proton collisions. Here,  $\langle N_{\rm coll}\rangle$ is the average number of binary nucleon--nucleon collisions. It provides a measure of the modification of the quarkonium population due to the presence of the hot medium.

The experimentally observed prompt $J/\psi$ yield receives contributions not only from directly produced $J/\psi$ mesons but also from the decays of excited charmonium states. To facilitate a direct comparison with experimental measurements, we include feed-down contributions from the $\psi(2S)$, $\chi_{c0}$, $\chi_{c1}$, and $\chi_{c2}$ states. Similarly, for $\Upsilon(1S)$, we use the data-driven feed-down fractions of \cite{Boyd2023}. The detailed derivation of this is presented in Appendix \ref{app:feeddown}.

\section{Results and Discussion}
\label{results}

\subsection{Radial Probability density at different temperatures}

\begin{figure*}[t]
    \centering
    \begin{minipage}{0.48\textwidth}
        \centering
        \includegraphics[width=\linewidth]{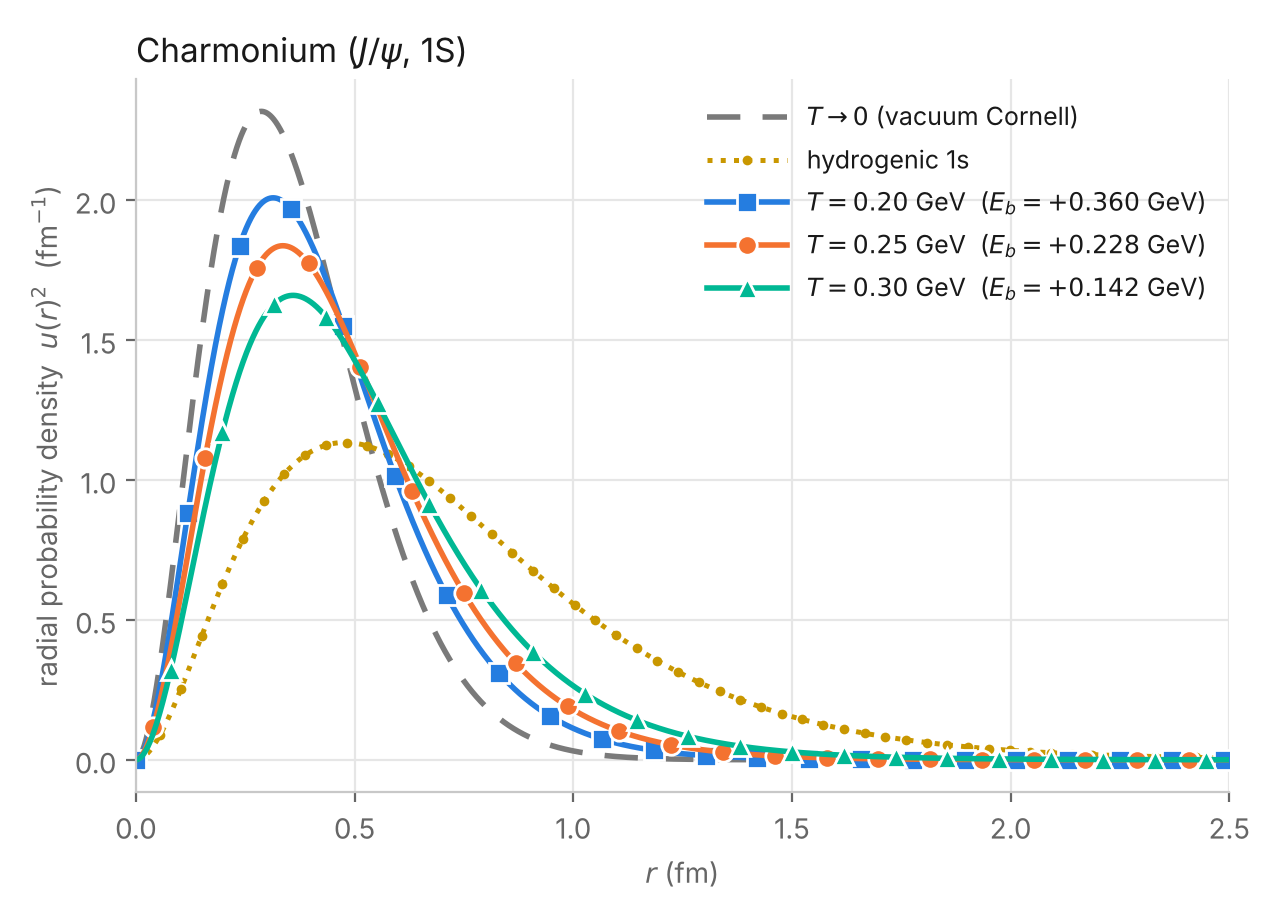}
        \caption{Radial probability density $P(r)$ vs r for $J/\psi$.}
        \label{fig:jpsi_probability}
    \end{minipage}
    \hfill
    \begin{minipage}{0.48\textwidth}
        \centering
        \includegraphics[width=\linewidth]{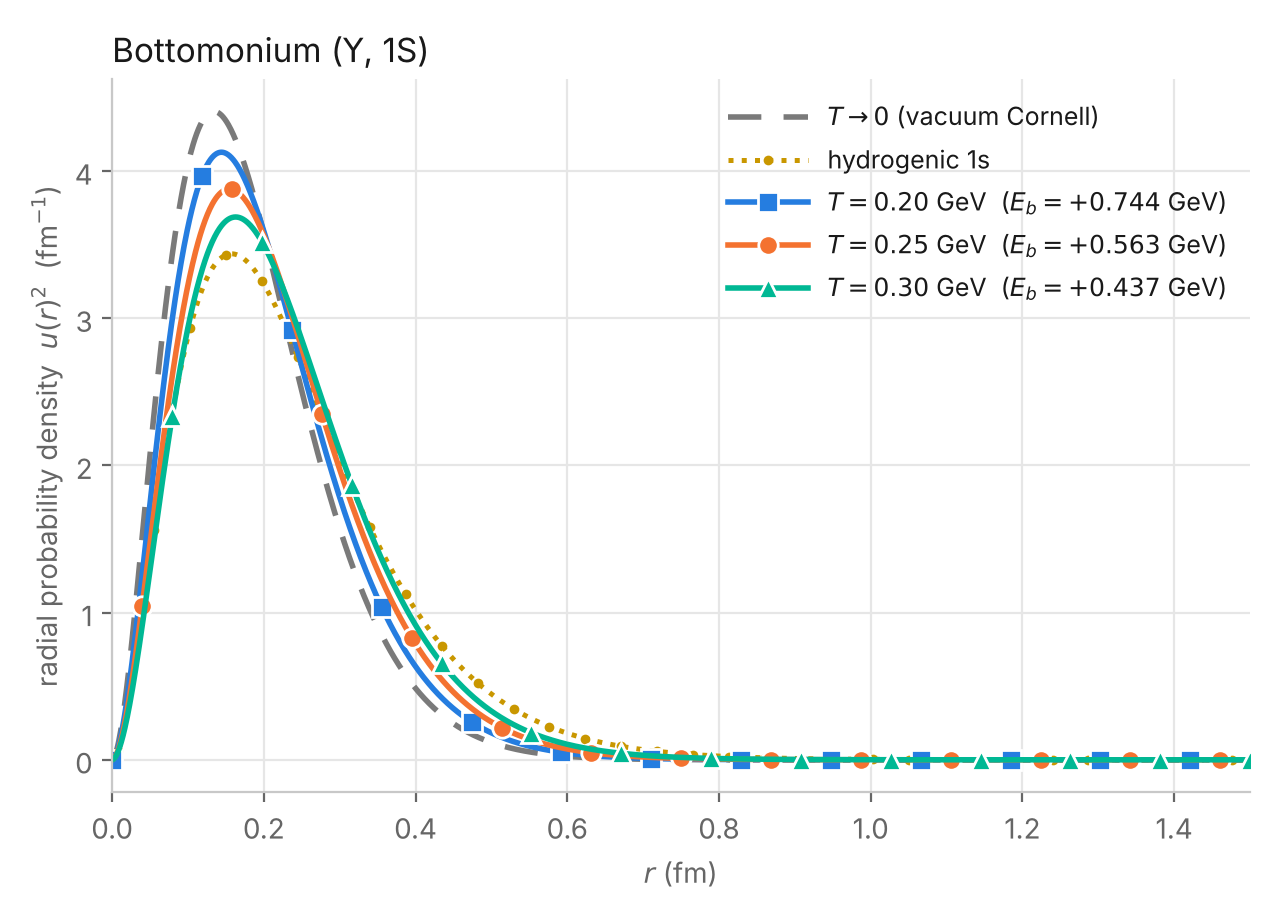}
        \caption{Radial probability density $P(r)$ vs r for $\Upsilon(1S)$.}
        \label{fig:upsilon_probability}
    \end{minipage}
\end{figure*}

We compare the radial probability densities from our numerically generated wavefunctions for J/$\psi$ at various temperatures to the analytical hydrogenic radial probability density in vacuum. 
 For the $J/\psi$ state, which is a $c\bar{c}$ bound state in the
$1S$ ($n=1,\ell=0$) state, the hydrogenic wavefunction is
\begin{equation}
    \psi_{J/\psi}(\mathbf{r})
    =
    \frac{1}{\sqrt{\pi a_0^3}}
    e^{-r/a_0},
\end{equation}
where the Bohr radius is
\begin{equation}
    a_0
    =
    \frac{1}{\mu C_F\alpha_0}
    =
    \frac{2}{m_Q C_F\alpha_0},
\end{equation}
with $\mu=m_Q/2$ being the reduced mass of the $Q\bar{Q}$ system. For this analytical wavefunction we use a fixed $\alpha_0 = 0.4$ which gives us $a_0$ = 0.48 fm for charmonium and  $a_0$ = 0.16 fm for bottomonium.
 Although their peaks are different at different temperatures, beyond a certain value of r they all seem to merge together and fall off for both charmonium and bottomonium. 
The bottomonium wavefunctions, numerical and hydrogenic, are more tightly bound than their charmonium counterparts.

As seen in Fig. \ref{fig:jpsi_probability} and \ref{fig:upsilon_probability}, the peak is highest for the radial probability density of the numerical solution to the vacuum Cornell potential. With increasing temperature, the densities exhibit spatial broadening as well as suppression of the peak. Higher temperatures therefore lead to increasing delocalization of the wavefunction, i.e., the state becomes less bound. The hydrogenic wavefunction appears to be more spread out, with the smallest peak. Any calculations done with the approximation of a hydrogenic wavefunction must therefore assume that the quarkonium is loosely bound.
Compared to $J/\psi$, where the numerical densities don't become negligible until $r>1$ fm, their $\Upsilon(1S)$ counterparts become insignificant for $r>0.6$ fm. Hence the $\Upsilon(1S)$ state is more tightly bound and smaller in radius.

\subsection{Dissociation Temperatures}
	
\begin{figure*}[t]
    \centering
    \begin{minipage}{0.48\textwidth}
        \centering
        \includegraphics[width=\linewidth]{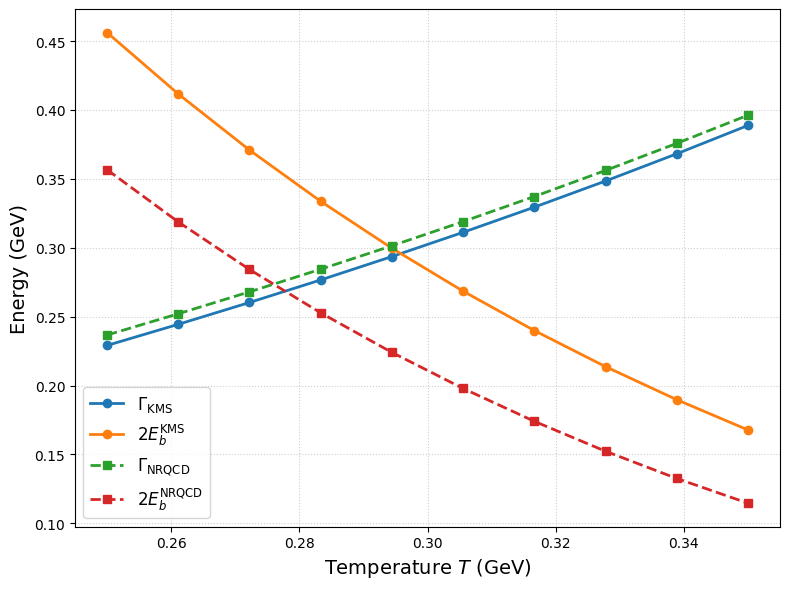}
        \caption{$J/\psi$ twice the binding energy and thermal width as a function of temperature with and without NRQCD corrections.}
        \label{fig:jpsi_td}
    \end{minipage}
    
\end{figure*}

\begin{figure*}[t]
    \centering
    \begin{minipage}{0.48\textwidth}
        \centering
        \includegraphics[width=\linewidth]{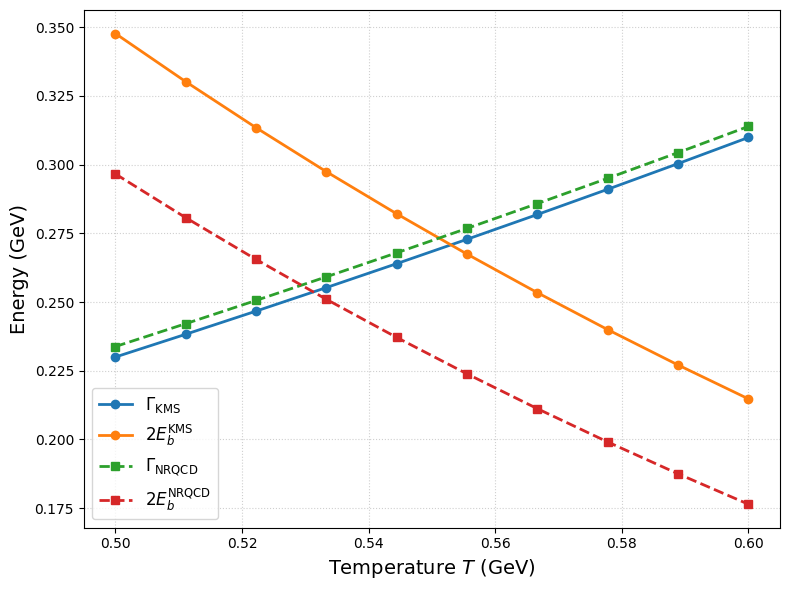}
        \caption{$\Upsilon(1S)$ twice the binding energy and thermal width as a function of temperature with and without NRQCD corrections.}
        \label{fig:upsilon_td}
    \end{minipage}
    \hfill
    \begin{minipage}{0.48\textwidth}
        \centering
        \includegraphics[width=\linewidth]{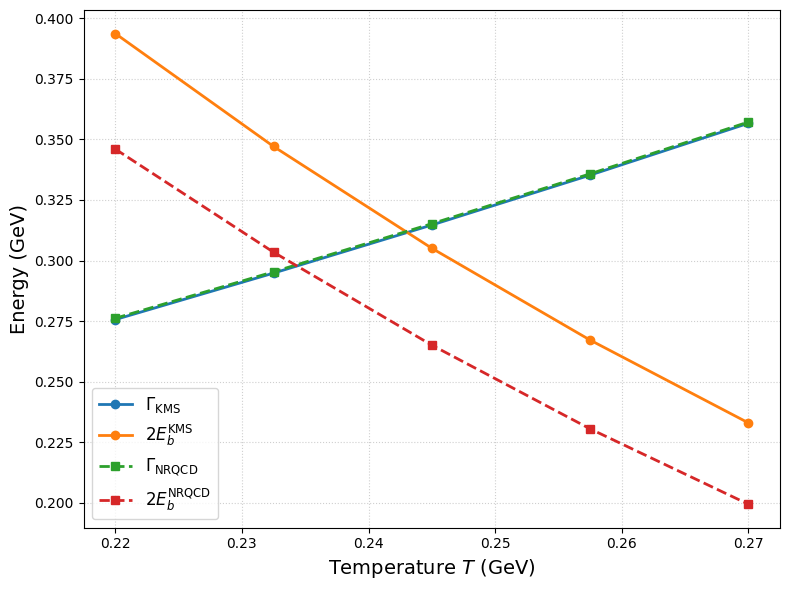}
        \caption{$\Upsilon(2S)$ twice the binding energy and thermal width as a function of temperature with and without NRQCD corrections}
        \label{fig:upsilon_2s_td}
    \end{minipage}
\end{figure*}

	Fig. \ref{fig:jpsi_td} shows the temperature dependence of twice the binding energies and thermal widths for the J/$\psi$ with and without NRQCD terms.  The intersections of these curves determine the dissociation temperatures $T_D$. Their bottomonium counterparts have their dissociation curves for $\Upsilon(1S)$ in Fig. \ref{fig:upsilon_td} and  for $\Upsilon(2S)$ in Fig. \ref{fig:upsilon_2s_td}. The dissociation temperatures for various charmonium and bottomonium states are summarized in Table \ref{tab:dissociation}.
	
	\begin{table}[h]
		\centering
		\begin{tabular}{lcc}
			\hline
			State & Without NRQCD (GeV) & With NRQCD (GeV)\\
			\hline
			$J/\psi(1S)$ & 0.298 & 0.278\\
            $\eta_c $ & 0.298 & 0.305\\
			$\psi(2S)$ & $<T_c$ & $<T_c$ \\
            $\chi_{cj}$ & $<T_c$  & $<T_c$ \\
            $\Upsilon(1S) $ & 0.558 & 0.532\\
	        $\eta_b $ & 0.558 & 0.567\\
            $\Upsilon(2S)$ & 0.243 & 0.235\\
            $\chi_{b0} $ & 0.280 & 0.287\\
            $\chi_{b1} $ & 0.280 & 0.281\\
            $\chi_{b2} $ & 0.280 & 0.276\\
			\hline
		\end{tabular}
		\caption{Calculated dissociation temperatures of charmonium and bottomonium states.}
		\label{tab:dissociation}
	\end{table}
	
\begin{table*}[t]
\centering
\renewcommand{\arraystretch}{1.5}
\begin{tabular}{llcc}
\hline\hline
\textbf{Source} & \textbf{Method} &
$T_D^{J/\psi}$~[MeV] &
$T_D^{\psi(2S)}$~[MeV] \\
\hline
This work (KMS)                          & Schr\"{o}dinger equation for KMS  & 298           & <$T_c$ \\
This work (NRQCD)                        & Schr\"{o}dinger equation + NRQCD perturbations & 278          &  < $T_c$ \\
Mocsy \& Petreczky~\cite{Mocsy2007} & Lattice Based potential, Spectral fn & 185--200  & 160--170 \\
Margotta et al.~\cite{Margotta2011}   & Complex HTL & $\sim$248 &  $\sim$163 \\
\hline\hline
\end{tabular}
\caption{Comparison of $J/\psi$ and $\psi(2S)$ dissociation temperatures from this work
and two reference calculations. $T_c = 160$~MeV is used throughout.}
\label{tab:Td_comparison}
\end{table*}

\begin{table*}[t]
\centering
\renewcommand{\arraystretch}{1.5}
\begin{tabular}{llcc}
\hline\hline
\textbf{Source} & \textbf{Method} &
$T_D^{\Upsilon(1S)}$~[MeV] &
$T_D^{\Upsilon(2S)}$~[MeV] \\
\hline
This work (KMS)   & Schr\"{o}dinger equation for KMS               & 558       & 243       \\
This work (NRQCD) & Schr\"{o}dinger equation + NRQCD perturbations  & 532       & 235       \\
Krouppa et al~\cite{Krouppa2018} & Lattice-vetted complex potential, & $\sim$310 & $\sim$186 \\
Margotta et al.~\cite{Margotta2011}    & Complex HTL,                      & $\sim$434 & $\sim$232 \\
\hline\hline
\end{tabular}
\caption{Comparison of $\Upsilon(1S)$ and $\Upsilon(2S)$ dissociation temperatures
from this work and two reference calculations. $T_c = 160$~MeV is used throughout.}
\label{tab:Td_comparison_ups}
\end{table*}

	The inclusion of NRQCD corrections lowers the dissociation temperature of the S-wave vector state J/$\psi$. The spin-triplet state J/$\psi$ has a significant reduction in its dissociation temperature by $\sim 7\%$. The excited $\psi(2S)$ and P-wave states $\chi_{cj}$, $j=0,1,2$, seemed to dissociate earlier than the crossover temperature $T_c = 0.16$ GeV \cite{Mitra2026}, therefore we are not reporting the dissociation temperatures. Since the QGP medium doesn't exist before said temperature, we take it that these particular charmonium states and all those more excited than them are too unstable to last long enough after $T_c$ and decay very quickly.
    The spin-singlet pseudoscalar state $\eta_c$ had an increase of $\sim 2\%$. For the S-waves, only contributions were from the Darwin and hyperfine terms, most notably due to the contact interactions in them, whereas the spin-orbit coupling and the tensor term were zero at $\ell = 0$. $J/\psi$ and $\eta_c$ are both degenerate states with the same value of $T_D$ under the KMS potential. However, the introduction of the hyperfine term causes a splitting, which results in them having different $T_D$. For the $\eta_c$ particle, the hyperfine contribution has the opposite sign and three times the magnitude of its $J/\psi$ counterpart. It outweighs the (positive) Darwin shift and flips the net sign. The net effect is a small increase in $T_D$.
    
    For $\Upsilon(1S)$, we see a $\sim 5\%$ decrease in dissociation temperature, while $\eta_b$ showed a $\sim 2\%$ increase. The decrease in $T_D$ for $\Upsilon(2S)$ was around $\sim 3\%$. 
    This difference in behavior between the charmonium and bottomonium states is expected, as the bottomonium is a much more tightly bound state and doesn't decay as easily. 
    For the bottomonium spin-singlet $\eta_b$, as in charmonium, we get to see an increased $T_D$.
   For the $P$-wave states, the spin--orbit and tensor terms split the
$\chi_{bJ}$ multiplet through the different values of
$\expval{\mathbf{L}\cdot\mathbf{S}}$ and $\expval{S_{12}}$. For
$\chi_{b0}$ ($\expval{\mathbf{L}\cdot\mathbf{S}}=-2$, $\expval{S_{12}}=-1$),
both terms lower the energy, so the state becomes more bound and results in a net increase in $T_D$. For $\chi_{b1}$
($\expval{\mathbf{L}\cdot\mathbf{S}}=-1$, $\expval{S_{12}}=1/2$), the two
terms have opposite signs: the tensor term partially offsets the binding
from the spin--orbit term, giving a small net increase in $T_D$. For $\chi_{b2}$ ($\expval{\mathbf{L}\cdot\mathbf{S}}=1$,
$\expval{S_{12}}=-1/10$), the repulsive spin--orbit contribution dominates
the small attractive tensor contribution, and $T_D$ decreases by a small amount. In all three cases, the imaginary NRQCD contributions change
the width by less than 1~MeV, so the shifts in $T_D$ arise from the
binding energy.
We also compare the decay widths of $\Upsilon(1S)$ obtained with and without the NRQCD corrections, which are found to be 0.212 GeV and 0.208 GeV, respectively. The ones from lattice QCD reported in Ref. [24], are 0.280 GeV and 0.250 GeV, respectively.
	Another noticeable feature in the curves is the closeness of the thermal widths to each other before and after NRQCD corrections as opposed to the binding energies where the difference appears to be more pronounced. The effect is more notable for higher excited states  $\Upsilon(2S)$
    where the widths with and without corrections nearly merge with each other. 
	The calculated dissociation temperatures also exhibit the expected sequential suppression hierarchy,
	
	\begin{equation}
	    	T_D(\Upsilon(1S))>T_D(\chi_b)>T_D(\Upsilon(2S))
	\end{equation}
	
	indicating that the more weakly bound excited states melt close to the crossover temperature, while the ground-state $\Upsilon(1S)$ survives to higher temperatures.
   Tables \ref{tab:Td_comparison} and \ref{tab:Td_comparison_ups} compare the obtained dissociation temperatures with both lattice-vetted potential and complex HTL results. Our numerical $T_D$ for both charmonium and bottomonium are higher than the results obtained via the lattice-vetted potential \cite{Mocsy2007, Krouppa2018} as well as complex Hard Thermal Loop \cite{Margotta2011}. This is because the continuum threshold $V_{KMS}(\infty) = 2\sigma/m_D$ is high; it is about $0.59$ GeV at T = $0.25$ GeV, which we can see in Figs. \ref{fig:ReV_c} and \ref{fig:ReV_b}, which gives us higher values for binding energy.
   While the addition of NRQCD terms was small compared to the KMS potential, here the shift in binding energy is not so small. For $J/\psi$, at $T=0.25$ GeV, the shift is $\approx 22\%$ and $T=0.35$ GeV, the shift is $\approx 30\%$.

\subsection{Survival Probabilities of J/$\psi$ and $\Upsilon(1S)$}
	
\begin{figure*}[t]
    \centering
    \begin{minipage}{0.48\textwidth}
        \centering
        \includegraphics[width=\linewidth]{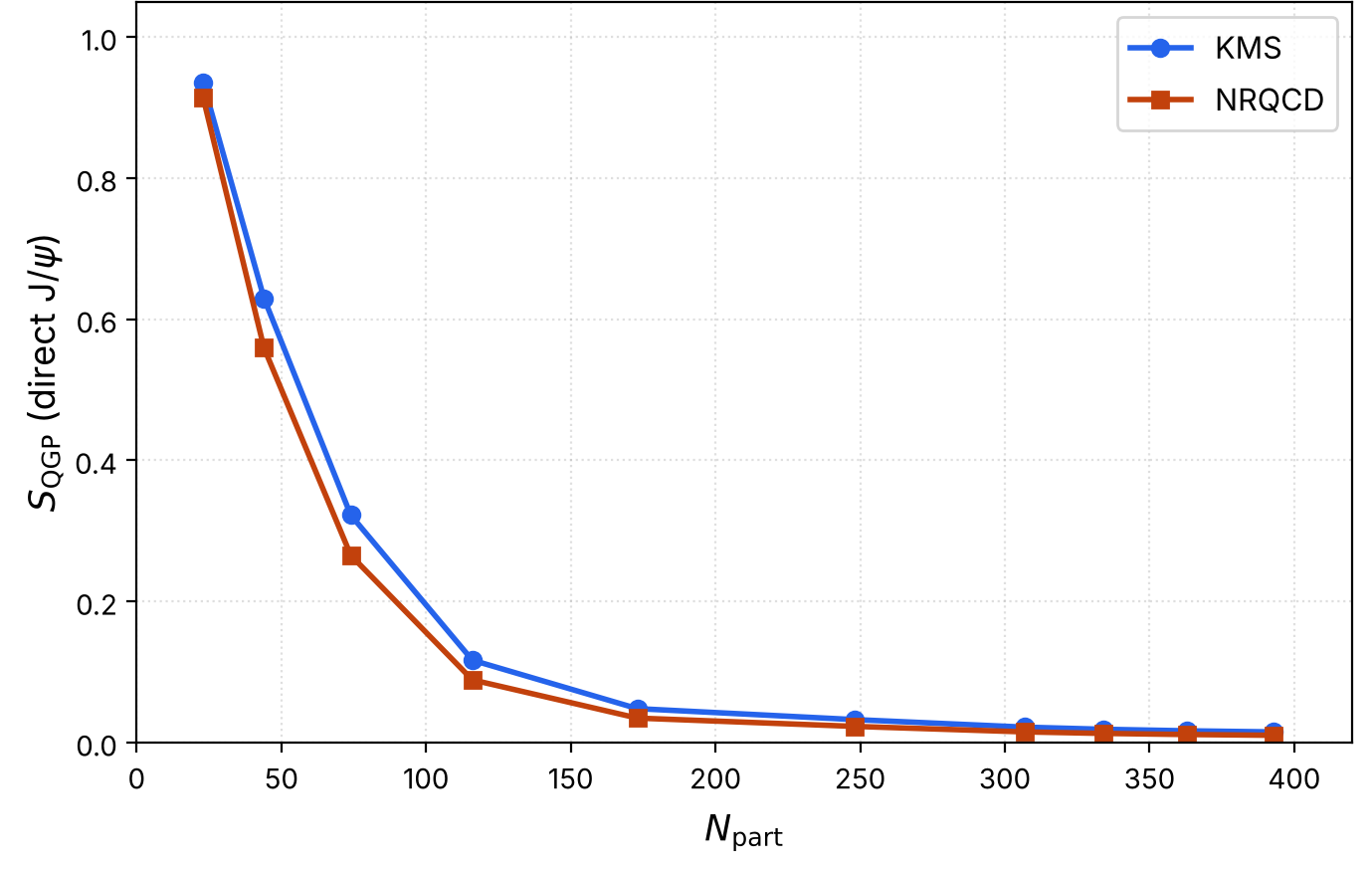}
        \caption{$J/\psi$ survival probability vs N$_{part}$ in Pb--Pb collisions at $\sqrt{s_{NN}}=2.76$ TeV, $2.5<y<4$.}
        \label{fig:jpsi_survival}
    \end{minipage}
    \hfill
    \begin{minipage}{0.48\textwidth}
        \centering
        \includegraphics[width=\linewidth]{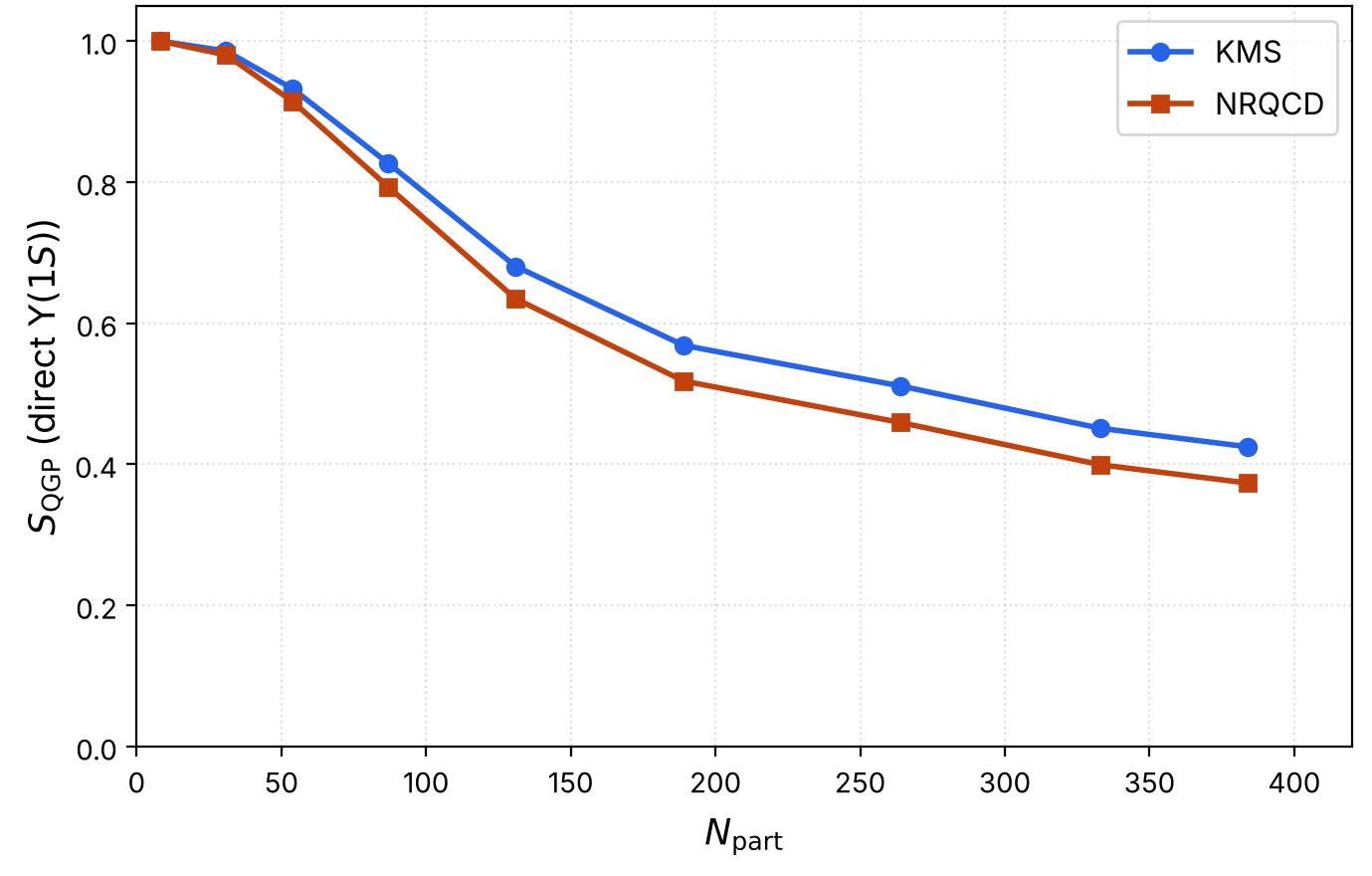}
        \caption{$\Upsilon(1S)$ survival probability vs N$_{part}$ in Pb--Pb collisions at $\sqrt{s_{NN}}=5.02$ TeV, $|y|<2.4$.}
        \label{fig:upsilon_survival}
    \end{minipage}
\end{figure*}

	To investigate the phenomenological consequences of these modified thermal widths, the calculated decay rates were incorporated to evaluate the survival probability as a function of collision centrality. Fig. \ref{fig:jpsi_survival} presents the survival probabilities of the $J/\psi$ state with and without NRQCD corrections as a function of the number of participating nucleons $N_{\rm part}$. For charmonium, to compare with ALICE results \cite{ALICE2014Jpsi}, we consider $\sqrt{s_{NN}}$ = $2.76$ TeV and use the initial temperatures and their corresponding N$_{part}$, dependent on centrality as shown in Table \ref{tab:centrality}.
	\begin{table}[h]
		\centering
		\caption{Centrality classes, number of participating nucleons, and initial temperatures at $\sqrt{s_{NN}}$ = 2.76 TeV}
		\label{tab:centrality}
		\begin{tabular}{ccc}
			\hline
			Centrality (\%) & $N_{\rm part}$ & $T_0$ (MeV) \\
			\hline
			0--2.5   & 393 & 446 \\
			2.5--5   & 363 & 443 \\
			5--7.5   & 334 & 439 \\
			7.5--10  & 307 & 434 \\
			10--20   & 248 & 420 \\
			20--30   & 173 & 408 \\
			30--40   & 116 & 371 \\
			40--50   & 74  & 317 \\
			50--60   & 44  & 267 \\
			60--70   & 23  & 207 \\
			\hline
		\end{tabular}
	\end{table}
For $\Upsilon(1S)$, to compare with CMS results at $\sqrt{s_{NN}}$ = $5.02$ TeV \cite{CMS2019}, the centrality and initial temperature relation we use is obtained from $2.76$ TeV values by linearly interpolating in $N_{part}$ to the CMS centrality classes. Since $s_0\propto T_0^3\propto dN_\mathrm{ch}/d\eta$ at fixed $\tau_0$ and transverse area, we rescale the initial temperatures by $(1.2)^{1/3}\approx 1.06$, corresponding to the approximately 20\% centrality-independent increase in $dN_\mathrm{ch}/d\eta$ from $\sqrt{s_{NN}}=2.76$ to $5.02$ TeV. The most peripheral bin is a linear extrapolation. The values are listed in Table \ref{tab:centrality_temperature}.
\begin{table}[htbp]
    \centering
    \caption{Centrality classes, number of participating nucleons, and initial temperatures at 5.02 TeV}
    \label{tab:centrality_temperature}
    \begin{tabular}{ccc}
        \hline
        Centrality (\%) & $\langle N_{\mathrm{part}} \rangle$ & $T_0$ (MeV) \\
        \hline
        0--5    & 384 & 475 \\
        5--10   & 333 & 468 \\
        10--20  & 264 & 452 \\
        20--30  & 189 & 438 \\
        30--40  & 131 & 406 \\
        40--50  & 87  & 356 \\
        50--60  & 54  & 302 \\
        60--70  & 31  & 244 \\
        70--100 & 8   & 176 \\
        \hline
    \end{tabular}
\end{table}

We see that with increasing centrality the initial temperature also increases; consequently, the time to cool down to the temperature 190 MeV also increases. The effect of this is manifest in the survival probability plots. \\
The survival is high at low centrality and quickly decays to small values for the more central collisions. This reflects that the medium suppression is too high if we do not take regeneration effects into account. Intuitively, this would point to the fact that medium interaction directly contributes to the bound state decay and hence increases the decay width with a denser environment. 

\subsection{$R_{AA}$ of J/$\psi$ and $\Upsilon(1S)$}
\begin{figure*}[t]
    \centering
    \begin{minipage}{0.48\textwidth}
        \centering
        \includegraphics[width=\linewidth]{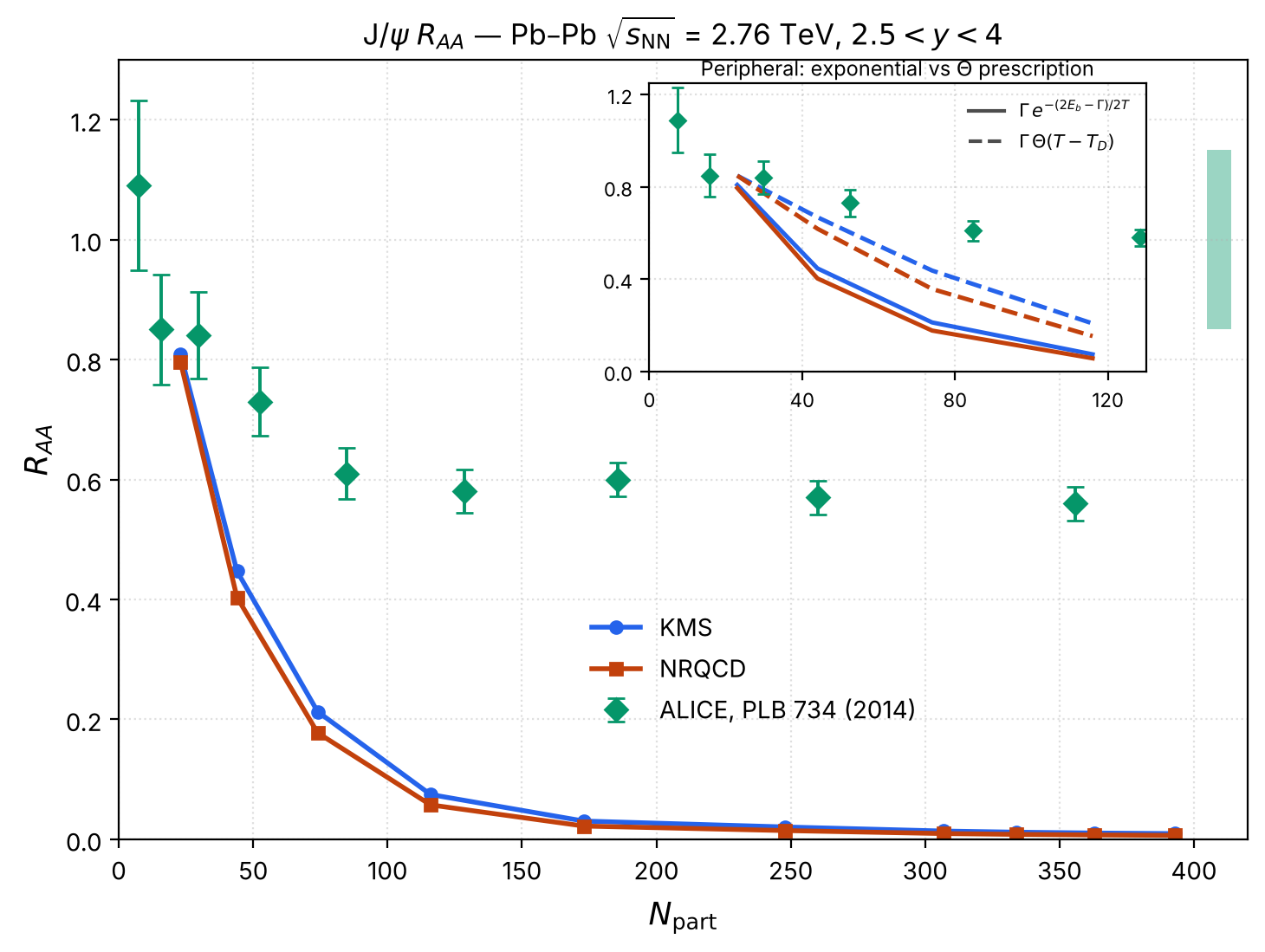}
        \caption{$J/\psi$ nuclear modification factor $R_{AA}$ vs N$_{part}$ in Pb--Pb collisions at $\sqrt{s_{NN}}=2.76$ TeV, $2.5<y<4$. Inset: exponentially suppressed decay width vs $\Theta$ suppressed decay width prescription }
        \label{fig:jpsi_raa}
    \end{minipage}
    \hfill
    \begin{minipage}{0.48\textwidth}
        \centering
        \includegraphics[width=\linewidth]{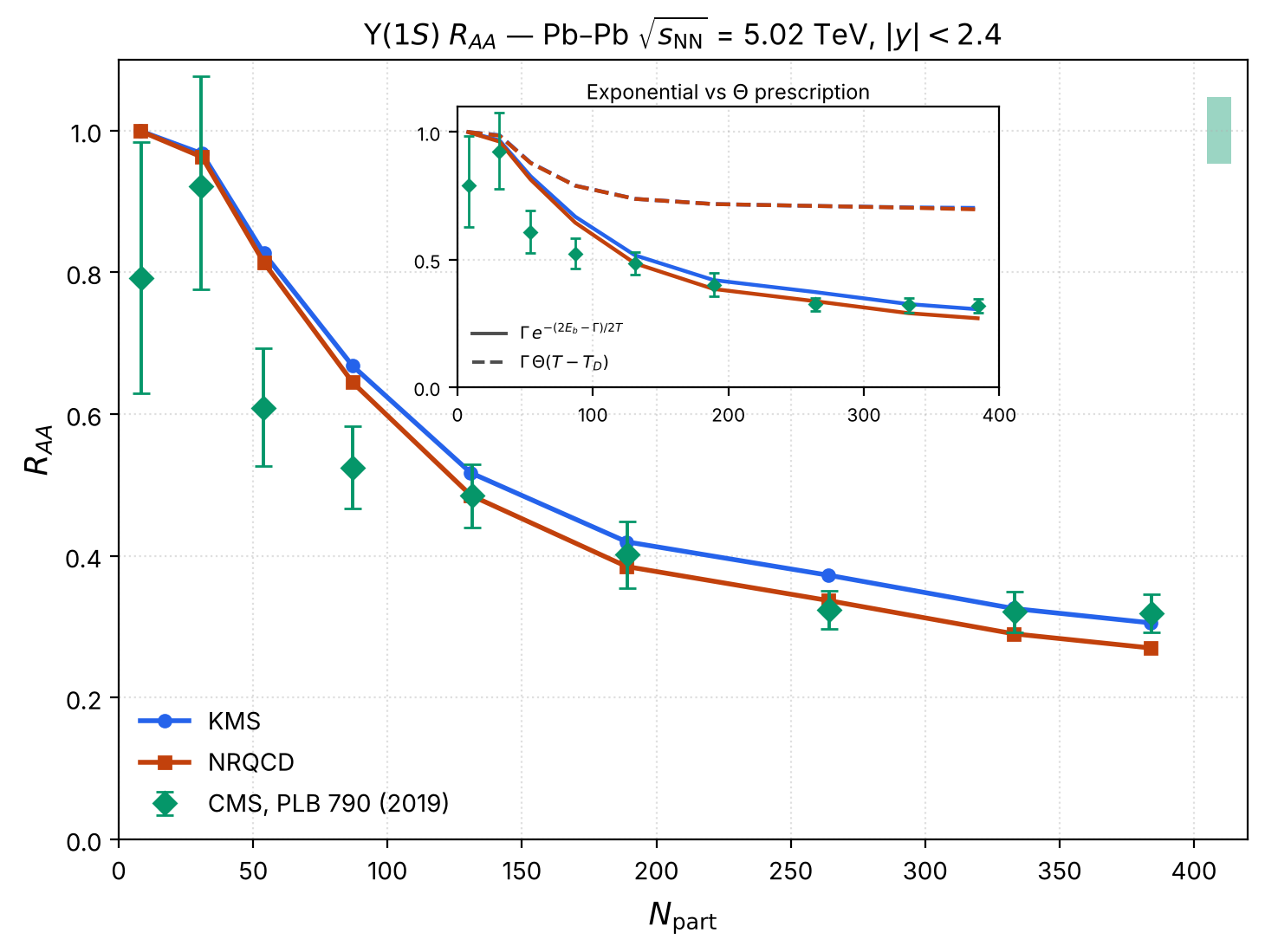}
        \caption{$\Upsilon(1S)$ nuclear modification factor $R_{AA}$ vs N$_{part}$ in Pb--Pb collisions at $\sqrt{s_{NN}}=5.02$ TeV, $|y|<2.4$. Inset: exponentially suppressed decay width vs $\Theta$ suppressed decay width prescription}
        \label{fig:upsilon_raa}
    \end{minipage}
\end{figure*}

As seen in Figs. \ref{fig:jpsi_raa} and \ref{fig:upsilon_raa}, the $R_{AA}$ values for $J/\psi$ and $\Upsilon(1S)$ monotonically decrease with increasing centrality with and without NRQCD corrections, indicating increased decay due to medium interactions. The corrected $R_{AA}$ is lower than that of the uncorrected ones, as expected, primarily due to the shifting of the dissociation temperature, allowing more decay to take place for a longer time, and also, to a lesser extent, due to additional contributions to the thermal width. \\
In the most peripheral bins, the calculated $R_{AA}$ agrees well with the ALICE data, but increasingly underestimates the measurements towards central collisions, owing to the omission of charmonium regeneration in the medium. At LHC energies, the large number of $c\bar{c}$ pairs produced in central collisions makes regeneration of $J/\psi$ a significant contribution, particularly at low $p_T$ \cite{Andronic2019}. Its incorporation is therefore essential for a quantitative assessment of the NRQCD corrections against experimental data.

In contrast, the calculated $R_{AA}$ for $\Upsilon(1S)$ exhibits much better agreement with the CMS measurements \cite{CMS2019} within the prescription of Eq. \ref{eq:decay_scheme}. This difference can be attributed, in part, to the substantially smaller number of $b\bar{b}$  pairs produced in central collisions. Since the regeneration yield scales approximately quadratically with the number of heavy-quark pairs \cite{Andronic2007PLB}, regeneration is expected to play a considerably smaller role in bottomonium production \cite{Andronic2007NPA}. Furthermore, the large binding energy of the $\Upsilon(1S)$ makes its suppression predominantly sensitive to the hottest stage of the medium evolution. Consequently, neglecting regeneration has a substantially greater impact on the charmonium results than on those for bottomonium.

For $\Upsilon(1S)$, in peripheral collisions ($N_\mathrm{part} \lesssim 90$), the measured $R_{AA}$ lies below both calculated curves. 
The NRQCD curve follows the data more closely, remaining within the experimental uncertainties for $N_\mathrm{part} \gtrsim 130$ and falling slightly below the measured values only in the two most central bins. In contrast, the KMS curve remains above the data for $N_\mathrm{part} \lesssim 330$ and agrees with it only in the most central bin, corresponding to $N_\mathrm{part} \approx 384$.

It is to be noted that since the dissociation temperatures obtained for $\Upsilon(1S)$ were higher than the initial temperatures of all centralities, suppression would not have happened with the $\Theta$ prescription, as confirmed by the inset of Fig. \ref{fig:upsilon_raa}, where the curve sits flat at 0.76. All of the direct $\Upsilon(1S)$ suppression, and the NRQCD effect on its $R_{AA}$, comes from Eq. \ref{eq:decay_scheme}. Had we incorporated gluodissociation, we might have obtained a $T_D$ for $\Upsilon(1S)$ lower than the initial temperatures of high $N_{part}$.
\begin{figure*}[t]
    \centering
    \begin{minipage}{0.48\textwidth}
        \centering
        \includegraphics[width=\linewidth]{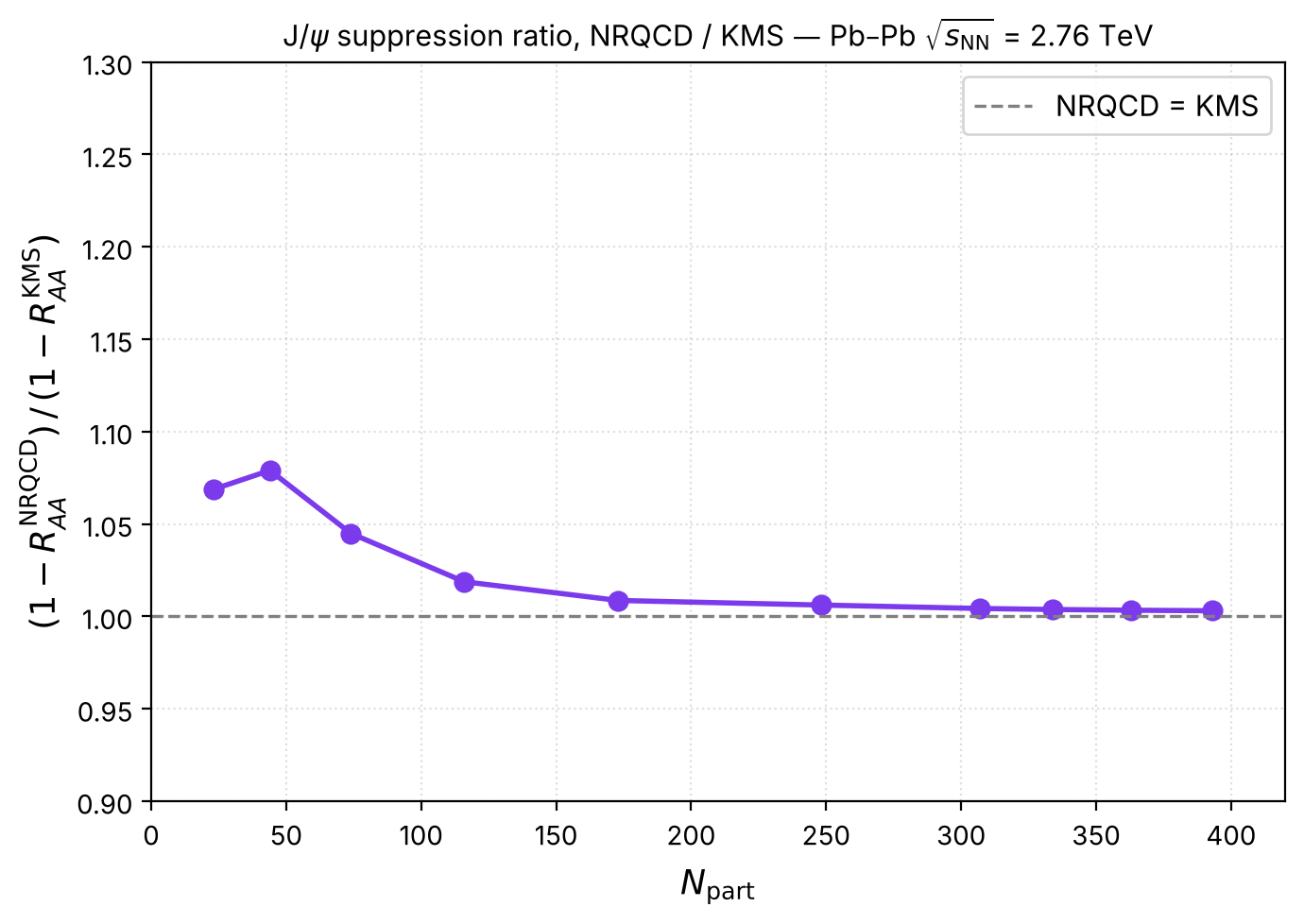}
        \caption{$J/\psi$ suppression ratio: NRQCD/KMS in Pb--Pb collisions at $\sqrt{s_{NN}}=2.76$ TeV.}
        \label{fig:jpsi_ratio}
    \end{minipage}
    \hfill
    \begin{minipage}{0.48\textwidth}
        \centering
        \includegraphics[width=\linewidth]{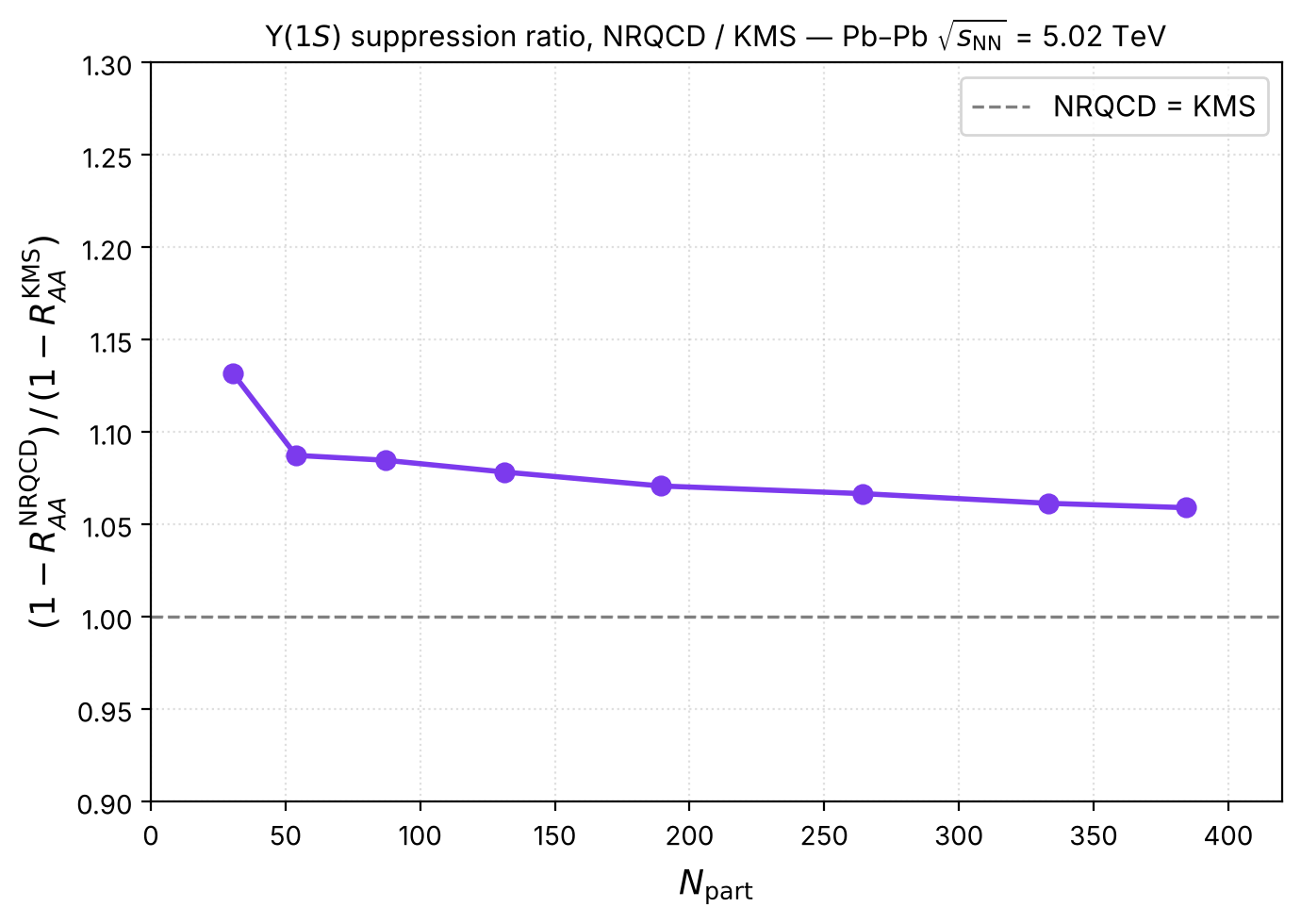}
        \caption{$\Upsilon(1S)$ suppression ratio: NRQCD/KMS in Pb--Pb collisions at $\sqrt{s_{NN}}=5.02$ TeV.}
        \label{fig:upsilon_ratio}
    \end{minipage}
\end{figure*}
We define the medium-induced suppression as 1-R$_{AA}$. To understand the effects of the NRQCD corrections, we plot the fractional suppression, i.e., the ratio of the suppression in the medium with and without the corrections for both J/$\psi$ Fig. \ref{fig:jpsi_ratio} and $\Upsilon(1S)$ Fig. \ref{fig:upsilon_ratio}.\\
While this ratio starts out at 1.07 for J/$\psi$ at low N$_{part}$, it peaks at N$_{part} \sim$ 50 around 1.08 and later saturates close to 1 at high N$_{part}$. So while it is clear that the corrections do increase suppression of J/$\psi$, the fractional suppression doesn't monotonically increase with centrality, nor is the corrected suppression appreciably large at high centrality. In fact, the effects of the corrections become more and more negligible at high centrality.\\

For $\Upsilon(1S)$, however, the fractional suppression starts out high, drops, and then saturates at around 1.05. Though, yet again, the change in fractional suppression with centrality is uneven, it does decrease with N$_{part}$ and saturates at a value greater than 1, as opposed to J/$\psi$ where the ratio is close to 1. So one can see that the fractional suppression is larger for a more tightly bound state.

One must keep in mind that these results do not account for several effects such as regeneration, cold nuclear matter effects, gluodissociation, etc., the addition of which could change the trend and saturation of the suppression.

\section{Conclusion and outlook}
\label{conclusion}
In this work, we have investigated the in-medium properties and survival of charmonium and bottomonium states in a hot quark--gluon plasma by incorporating leading relativistic corrections from NRQCD into the thermal heavy-quark potential. We started from the KMS potential and solved the Schrödinger equation numerically to obtain the in-medium wavefunctions, binding energies, and thermal widths. We used those numerically obtained wavefunctions to calculate the leading $\mathcal{O}(1/m_Q^2)$ Darwin, spin--orbit, tensor, and hyperfine corrections to the binding energies and thermal widths at different temperatures for charmonium and bottomonium.

The inclusion of the NRQCD terms produces systematic modifications of the quarkonium spectrum. In particular, the relativistic corrections reduce the binding energies and consequently lower the dissociation temperatures of the vector quarkonium states $J/\psi, \Upsilon(1S), \Upsilon(2S)$  and raise them for the pseudoscalar $\eta_c,\eta_b$. For the $J/\psi$, the dissociation temperature is reduced from approximately $298~\mathrm{MeV}$ to $278~\mathrm{MeV}$, while for $\Upsilon(1S)$ the reduction was from around $558~\mathrm{MeV}$ to $532~\mathrm{MeV}$. The excited states for both charmonium and bottomonium exhibited an even stronger sensitivity to the medium by dissociating at lower temperatures. The hierarchy of dissociation temperatures remains consistent with the expected pattern, with the tightly bound $J/\psi$ surviving to higher temperatures than the more weakly bound excited states.

The resulting thermal widths from Landau damping and additional imaginary NRQCD corrections were subsequently incorporated into a 3D cylindrical Bjorken-expanding medium to calculate the $J/\psi$ and $\Upsilon(1S)$ survival probabilities. The survival probabilities decreased with increasing collision centrality, reflecting the higher initial temperatures and stronger medium effects in central collisions. The inclusion of the NRQCD corrections led to additional suppression, with the effect being particularly pronounced for the heavier and more strongly bound bottomonium.

Finally, the feed-down contributions from excited charmonium and bottomonium states were incorporated to obtain the prompt $J/\psi$ and $\Upsilon(1S)$ nuclear modification factor. The results demonstrate that modifications of the excited states and their survival probabilities can propagate directly into the observable $J/\psi$ and $\Upsilon(1S)$ suppression at $\sqrt{s_{NN}}$ =2.76 TeV at forward rapidity and $\sqrt{s_{NN}}$ = 5.02 TeV at mid-rapidity, respectively. While for both quarkonia, NRQCD corrections demonstrated a lowering of R$_{AA}$, the numerical results for $J/\psi$ were further from experimental results due to the neglect of the regeneration effects, which dominate for the lighter charmonium. The numerical results for  $\Upsilon(1S)$ were closer to experiment, as a heavier mass would indicate a lower regeneration rate. They were, however, slightly higher than the measured results as opposed to charmonium, which one could attribute to the omission of additional effects such as cold nuclear matter (CNM) effects and gluodissociation.

Overall, our results show that a consistent treatment of the leading NRQCD corrections is a step towards a more complete description of quarkonium dynamics in the QGP. Relativistic corrections modify the bound-state structure, binding energies, dissociation rates, and ultimately the survival probability of quarkonia. These effects should therefore be taken into account when extracting in-medium properties of heavy quarkonia from heavy-ion collision observables.

It is worth emphasizing that the present treatment of the complex potential with NRQCD corrections should be viewed as a systematic phenomenological extension of the complex KMS potential, incorporating the leading Breit–Fermi/NRQCD interactions, rather than as a complete finite-temperature matching calculation of the imaginary NRQCD potentials. Furthermore, the dissociation mechanisms considered here arise from Landau damping and the associated imaginary potential contributions, which describe static in-medium interactions. Dynamical processes such as gluodissociation, involving singlet-to-octet transitions through the absorption of thermal gluons, are not included. Consequently, the calculated thermal widths and suppression observables should be interpreted within the limitations of the present potential-based framework.

Several interesting directions may emerge naturally from this study. First, it would be important to develop a systematic treatment of gluodissociation for the full KMS interaction, including the relativistic corrections, rather than relying on analytical expressions derived for an unscreened Coulomb potential. Second, incorporating the NRQCD corrections into coupled rate equations~\cite{DuRapp2015} would allow us to investigate their effects on both dissociation and regeneration, particularly for charmonium at high collision centrality. A more comprehensive description would also require a realistic treatment of cold nuclear matter effects and the space-time evolution of the medium. Finally, extending the present phenomenological framework towards a systematic NRQCD and potential-NRQCD description at finite temperature, and connecting it to an open quantum system formulation, would provide a more complete understanding of the interplay between relativistic interactions, thermal scattering, decoherence, and quarkonium survival in the QGP medium.

\section*{Acknowledgement}
We gratefully acknowledge Abhishek Mahapatra for his valuable insights and constructive discussions concerning the imaginary contribution to the spin-dependent interaction. D.G. (SRF Code: 231610146577) is supported by the Senior Research Fellowship of the University Grants Commission, India. V.C. acknowledges the Advanced Research Grant (ANRF/ARG/2025/002424/PS) from ANRF for financial support. We sought assistance on many details from Claude Opus 5.5 and GPT-6.

\bibliographystyle{apsrev4-2}
\bibliography{references}

%=========================================================
\appendix

\section{Derivation of the NRQCD Potential}
\label{app:nrqcd}

The potential used in this work is obtained by supplementing the
finite-temperature KMS interaction with the leading relativistic corrections
in the nonrelativistic expansion of QCD. At order $\mathcal{O}(1/m_Q^2)$,
the interaction contains the Darwin, spin--orbit, tensor, and hyperfine
spin--spin terms. These are the familiar Breit--Fermi corrections to the
heavy-quark potential and can be expressed in terms of the vector and scalar
components of the interaction \cite{Brambilla2005,EichtenFeinberg1981}.

For equal heavy-quark masses, we write the central potential as
\begin{equation}
V_{\mathrm{KMS}}(r,T)=V_V(r,T)+V_S(r,T),
\label{eq:app_central_decomposition}
\end{equation}
where $V_V$ denotes the Lorentz-vector component associated with
one-gluon exchange and $V_S$ denotes the Lorentz-scalar confining component.
The spin-dependent Breit--Fermi interactions are generated by
derivatives of these two components.

%---------------------------------------------------------
\subsection{Vector and Scalar Components}

The color-singlet one-gluon-exchange interaction carries the color factor
$C_F=4/3$. The finite-temperature vector component is the Debye-screened
Coulomb interaction
\begin{equation}
V_V(r,T) = -C_F\alpha_s\frac{(1+m_D r)\,e^{-m_D r}}{r}.
\label{eq:app_vector}
\end{equation}

The confining part is treated as a Lorentz scalar. In the KMS prescription,
the corresponding screened scalar contribution is
\begin{equation}
V_S(r,T)
=
\frac{2\sigma}{m_D}
\left(1-e^{-m_Dr}\right)
-\sigma r\, e^{-m_Dr}.
\label{eq:app_scalar}
\end{equation}

The central KMS interaction is consequently
\begin{equation}
\begin{aligned}
V_{\mathrm{KMS}}(r,T) ={}&
-C_F\alpha_s
\frac{(1+m_Dr)e^{-m_Dr}}{r}
\\
&+\frac{2\sigma}{m_D}
\left(1-e^{-m_Dr}\right)
\\
&-\sigma r\,e^{-m_Dr}.
\end{aligned}
\label{eq:app_central}
\end{equation}

The derivatives required for the Breit--Fermi corrections are obtained
straightforwardly. For the vector component,
\begin{equation}
\frac{dV_V}{dr}
=
C_F\alpha_s\,e^{-m_Dr}
\left(
\frac{1}{r^2}+\frac{m_D}{r}+m_D^2
\right),
\label{eq:app_VV_prime}
\end{equation}

\begin{equation}
\frac{d^2V_V}{dr^2}
=
-C_F\alpha_s\,e^{-m_Dr}
\left(
\frac{2}{r^3}+\frac{2m_D}{r^2}+\frac{m_D^2}{r}+m_D^3
\right).
\label{eq:app_VV_second}
\end{equation}

For the scalar component,
\begin{equation}
\frac{dV_S}{dr}
=
\sigma\,e^{-m_Dr}(1+m_Dr).
\label{eq:app_VS_prime}
\end{equation}

The Laplacian of the vector potential uses the distributional identity
\begin{equation}
\nabla^2\!\left(\frac{e^{-m_Dr}}{r}\right)
=
-4\pi\delta^{(3)}(\mathbf{r})
+\frac{m_D^2\,e^{-m_Dr}}{r},
\end{equation}
together with
\begin{equation}
\nabla^2\!\left(m_D\,e^{-m_Dr}\right)
=
m_D^3\,e^{-m_Dr} - \frac{2m_D^2\,e^{-m_Dr}}{r},
\end{equation}
to give
\begin{equation}
\nabla^2 V_V(r,T)
=
C_F\alpha_s\left[
4\pi\delta^{(3)}(\mathbf{r})
+\frac{m_D^2(1-m_Dr)\,e^{-m_Dr}}{r}
\right].
\label{eq:app_laplacian}
\end{equation}

These expressions provide the building blocks for all relativistic corrections
considered below.

%---------------------------------------------------------
\subsection{Darwin Interaction}

The Darwin interaction is a spin-independent relativistic correction arising
from the Foldy--Wouthuysen reduction of the Dirac Hamiltonian. For a
vector interaction, it is
\begin{equation}
V_D(r,T)=\frac{1}{4m_Q^2}\nabla^2 V_V(r,T).
\label{eq:app_darwin_general}
\end{equation}

Substituting Eq.~(\ref{eq:app_laplacian}),
\begin{equation}
V_D(r,T)
=
\frac{\pi C_F\alpha_s}{m_Q^2}
\delta^{(3)}(\mathbf{r})
+
\frac{C_F\alpha_s\,m_D^2}{4m_Q^2}
\frac{(1-m_Dr)\,e^{-m_Dr}}{r}
\label{eq:app_darwin}
\end{equation}

The first term is the familiar contact interaction. The second is a
finite-range thermal correction that changes sign at $r=1/m_D$,
reflecting the modified short-distance structure of the screened Coulomb
interaction compared to the pure Yukawa form.

In the zero-temperature limit $m_D\rightarrow0$,
\begin{equation}
V_D(r)
=
\frac{\pi C_F\alpha_s}{m_Q^2}
\delta^{(3)}(\mathbf{r}),
\label{eq:app_darwin_zero}
\end{equation}
which reproduces the standard Breit--Fermi contact term.

%---------------------------------------------------------
\subsection{Spin--Orbit Interaction}

The spin--orbit interaction couples the orbital angular momentum of the
quark-antiquark pair to its total spin $\mathbf{S}=\mathbf{S}_1+\mathbf{S}_2$.
For equal masses and a central interaction decomposed into vector and scalar
components, the Breit--Fermi spin--orbit term is
\begin{equation}
V_{LS}(r,T)
=
\frac{1}{2m_Q^2r}
\left[
3\frac{dV_V}{dr}
-
\frac{dV_S}{dr}
\right]
\mathbf{L}\cdot\mathbf{S}.
\label{eq:app_ls_general}
\end{equation}

Substituting Eqs.~(\ref{eq:app_VV_prime}) and (\ref{eq:app_VS_prime}),
\begin{equation}
\begin{aligned}
V_{LS}(r,T)
={}&\frac{e^{-m_Dr}}{2m_Q^2r}
\Bigg[
3C_F\alpha_s
\left(
\frac{1}{r^2}+\frac{m_D}{r}+m_D^2
\right)\\
&\qquad
-\sigma(1+m_D r)
\Bigg]\,
\mathbf{L}\cdot\mathbf{S}.
\end{aligned}
\label{eq:app_ls}
\end{equation}

The Coulomb and confining contributions enter with opposite signs because
of their different Lorentz structures. In the zero-temperature limit,
\begin{equation}
V_{LS}(r)
=
\left[
\frac{3C_F\alpha_s}{2m_Q^2r^3}
-
\frac{\sigma}{2m_Q^2r}
\right]
\mathbf{L}\cdot\mathbf{S},
\label{eq:app_ls_zero}
\end{equation}
which is the standard Cornell spin--orbit result.

%---------------------------------------------------------
\subsection{Tensor Interaction}

The tensor interaction originates from the non-central part of the vector
interaction. We define the tensor operator as
\begin{equation}
S_{12}
=
3(\mathbf{S}_1\cdot\hat{\mathbf{r}})
(\mathbf{S}_2\cdot\hat{\mathbf{r}})
-
\mathbf{S}_1\cdot\mathbf{S}_2.
\label{eq:app_S12}
\end{equation}

The Breit--Fermi tensor interaction for the vector potential is
\begin{equation}
V_T(r,T)
=
\frac{1}{3m_Q^2}
\left(
\frac{1}{r}\frac{dV_V}{dr}
-
\frac{d^2V_V}{dr^2}
\right)
S_{12}.
\label{eq:app_tensor_general}
\end{equation}

Using Eqs.~(\ref{eq:app_VV_prime}) and (\ref{eq:app_VV_second}),
\begin{equation}
\frac{1}{r}\frac{dV_V}{dr}
-
\frac{d^2V_V}{dr^2}
=
C_F\alpha_s\,e^{-m_Dr}
\left(
\frac{3}{r^3}+\frac{3m_D}{r^2}+\frac{2m_D^2}{r}+m_D^3
\right),
\end{equation}

so the tensor interaction becomes
\begin{equation}
V_T(r,T)
=
\frac{C_F\alpha_s\,e^{-m_Dr}}{3m_Q^2}
\left(
\frac{3}{r^3}+\frac{3m_D}{r^2}+\frac{2m_D^2}{r}+m_D^3
\right)
S_{12}.
\label{eq:app_tensor}
\end{equation}

The tensor interaction is purely vector in origin and receives no
contribution from the scalar confining potential. In the zero-temperature
limit,
\begin{equation}
V_T(r)
=
\frac{C_F\alpha_s}{m_Q^2r^3}
S_{12}.
\label{eq:app_tensor_zero}
\end{equation}

%---------------------------------------------------------
\subsection{Hyperfine Spin--Spin Interaction}

The hyperfine interaction describes the coupling between the spins of the
heavy quark and antiquark. It is generated by the chromomagnetic part of the
vector interaction and is proportional to the Laplacian of the vector
potential,
\begin{equation}
V_{SS}(r,T)
=
\frac{2}{3m_Q^2}
\nabla^2V_V(r,T)
\,
\mathbf{S}_1\cdot\mathbf{S}_2.
\label{eq:app_ss_general}
\end{equation}

Substitution of Eq.~(\ref{eq:app_laplacian}) gives
\begin{equation}
\begin{aligned}
V_{SS}(r,T) = \frac{2C_F\alpha_s}{3m_Q^2}
\Bigg[
&4\pi\delta^{(3)}(\mathbf{r})\\
&+\frac{m_D^2(1-m_Dr)e^{-m_Dr}}{r}
\Bigg]
\mathbf{S}_1\cdot\mathbf{S}_2.
\end{aligned}
\label{eq:app_ss}
\end{equation}

In the vacuum limit,
\begin{equation}
V_{SS}(r)
=
\frac{8\pi C_F\alpha_s}{3m_Q^2}
\delta^{(3)}(\mathbf{r})
\,\mathbf{S}_1\cdot\mathbf{S}_2,
\label{eq:app_ss_zero}
\end{equation}
which is the standard color-Coulomb Fermi contact interaction.

\section{Feed Down specifics for J/$\psi$ and $\Upsilon(1S)$}
\label{app:feeddown}
\subsection{Feed-down contribution for Charmonium}

Each state evolves independently through the quark--gluon plasma. The corresponding survival probabilities obtained from the time evolution are written as
\begin{equation}
\mathbf{S}_{charm}=
\begin{pmatrix}
S_{J/\psi}\\
S_{\psi(2S)}\\
S_{\chi_{c0}}\\
S_{\chi_{c1}}\\
S_{\chi_{c2}}
\end{pmatrix}.
\end{equation}

The relative primordial production fractions are taken to be
\begin{equation}
\mathbf{f}_{charm} =
\begin{pmatrix}
0.332\\
0.096\\
0.037\\
0.268\\
0.266
\end{pmatrix}
\end{equation}
which satisfy
\begin{equation}
\sum_i f_i=1.
\end{equation}

The experimentally observed charmonium populations are obtained by applying the feed-down matrix:
\begin{equation}
\mathbf{N}_{\mathrm{charm}}
=
\mathcal{F}\,
\mathrm{diag}(\mathbf{S})\,
\mathbf{f},
\end{equation}
where the $5\times5$ feed-down matrix is given by
\begin{equation}
\mathcal{F}_{charm}=
\begin{pmatrix}
1 & 0.615 & 0.0143 & 0.344 & 0.195\\
0 & 1 & 0 & 0 & 0\\
0 & 0 & 1 & 0 & 0\\
0 & 0 & 0 & 1 & 0\\
0 & 0 & 0 & 0 & 1
\end{pmatrix}.
\end{equation}

The off-diagonal elements in the first row correspond to the experimentally measured branching fractions for the decays
$\psi(2S)\rightarrow J/\psi+X$,
$\chi_{c0}\rightarrow J/\psi+\gamma$,
$\chi_{c1}\rightarrow J/\psi+\gamma$, and
$\chi_{c2}\rightarrow J/\psi+\gamma$, respectively~\cite{PDG2024}.

Consequently, the $J/\psi$ nuclear modification factor is obtained from the first component of the observed population, normalized to its corresponding proton--proton yield:
\begin{equation}
\begin{aligned}
R_{AA}^{J/\psi}
&= \frac{1}{0.536}\Big[
0.332\,S_{J/\psi}
+ 0.059\,S_{\psi(2S)}
\\
&\qquad
+ 0.001\,S_{\chi_{c0}}
+ 0.092\,S_{\chi_{c1}}
+ 0.052\,S_{\chi_{c2}}
\Big].
\end{aligned}
\end{equation}

The primordial production fractions are chosen such that, after applying the measured branching ratios, the resulting prompt $J/\psi$ composition reproduces the experimentally observed feed-down fractions in proton--proton collisions~\cite{Faccioli2008}. The branching fractions are taken from the latest Particle Data Group compilation~\cite{PDG2024}. This procedure assumes that each charmonium state propagates independently through the medium and undergoes its vacuum decay only after exiting the quark--gluon plasma.

\subsection{Feed-down contribution to $\Upsilon(1S)$}

The observed $\Upsilon(1S)$ yield receives contributions from the decays of
excited bottomonium states in addition to direct production. We account for
this using the feed-down fractions $F_i$, defined as the fraction of the
observed $\Upsilon(1S)$ yield in proton--proton collisions that originates
from state $i$, so that $\sum_i F_i = 1$. We take these from the data-driven
extraction of Boyd \textit{et al.}~\cite{Boyd2023}, which combines fits to
the ATLAS, CMS and LHCb cross sections with PDG branching
fractions~\cite{PDG2024}. Since the fractions depend on transverse momentum,
we use the values of the CMS+LHCb fit at
$\langle p_T\rangle \approx 5.75$~GeV:
\begin{equation}
\begin{aligned}
&F_{\Upsilon(1S)}^{\rm dir} = 0.767, \quad
F_{\Upsilon(2S)} = 0.0561, \quad
F_{\chi_b(1P)} = 0.129, \\
&F_{\Upsilon(3S)} = 0.0078, \quad
F_{\chi_b(2P)} = 0.040 .
\end{aligned}
\label{eq:upsilon_fd_fractions}
\end{equation}

Assuming that each state propagates independently through the medium and
decays only after leaving it, the prompt nuclear modification factor is
\begin{equation}
R_{AA}^{\Upsilon(1S)} = \sum_i F_i\, S_i ,
\label{eq:upsilon_raa_general}
\end{equation}
where $S_i$ is the survival probability of state $i$. We do not compute the
$\Upsilon(3S)$ and $\chi_b(2P)$ states separately, but absorb them into the
$\Upsilon(2S)$ and $\chi_b(1P)$ channels, respectively. The 3 $\chi_b(1P)$ states have been summed over. This gives
\begin{equation}
R_{AA}^{\Upsilon(1S)}
= 0.767\,S_{\Upsilon(1S)}
+ 0.064\,S_{\Upsilon(2S)}
+ 0.169\,S_{\chi_b(1P)} .
\label{eq:upsilon_raa}
\end{equation}

Being more weakly bound than their lower-lying partners, the $\Upsilon(3S)$
and $\chi_b(2P)$ dissociate at lower temperatures, so assigning them the
partner survival probabilities gives an upper bound on their contribution
to $R_{AA}$. The resulting overestimate is at most
$0.0078\,S_{\Upsilon(2S)} + 0.040\,S_{\chi_b(1P)} \le 0.048$. It is largest
in peripheral collisions and small in central collisions, where
$S_{\Upsilon(2S)}$ and $S_{\chi_b(1P)}$ are strongly suppressed, consistent
with the near-complete suppression of $\Upsilon(3S)$ observed by
CMS~\cite{CMS2019}.

\end{document}